\documentclass[a4paper,UKenglish,cleveref, autoref, thm-restate]{lipics-v2021}

\hideLIPIcs  

\usepackage{stmaryrd}
\usepackage{tikz}
\usepackage{amsmath}
\usetikzlibrary{shapes.geometric}
\usepackage{algorithm}
\usepackage{algpseudocode}
\usepackage{xspace}
\allowdisplaybreaks

\newcommand{\transp}[1]{#1^T}
\newcommand{\LetIn}[3]{\mathsf{let}\ #1=#2\ \mathsf{in}\ #3}
\newcommand{\rowdom}{\mathbf{1}}
\DeclareMathOperator{\diag}{\mathsf{diag}}
\DeclareMathOperator{\Apply}{\mathsf{apply}}

\newcommand{\size}{{\sf size}}
\newcommand{\scm}{\mathcal{S}}
\newcommand{\lang}{{\sf MATLANG}\xspace}
\newcommand{\langfor}{{\sf for}\text{-}\lang}
\newcommand{\sifor}{{\sf sifor}\text{-}\lang}
\newcommand{\clang}{{\sf cfor}\text{-}\lang}
\newcommand{\Wclang}{{\sf wcfor}\text{-}\lang}
\newcommand{\type}{{\sf type}}

\newcommand{\Mnam}{\mathcal{M}}
\newcommand{\Var}{\mathcal{V}}
\newcommand{\ttype}{\type_\scm}
\newcommand{\sem}[2]{\llbracket #1 \rrbracket #2}
\newcommand{\mat}{{\sf mat}}
\newcommand{\I}{\mathcal{I}}
\newcommand{\J}{\mathcal{J}}

\title{Matrix query languages for graph analytics}

\author{Ashkey Elizabeth Bince}{Eindhoven University of Technology, Netherlands}{a.ashkey.elizabeth.bince@tue.nl}{https://orcid.org/0000-0002-1825-0097}{}

\author{Robert Brijder}{Eindhoven University of Technology, Netherlands}{r.brijder@tue.nl}{https://orcid.org/0000-0002-8912-1735}{}

\authorrunning{A.\,E. Bince and R. Brijder} 

\Copyright{Ashkey Elizabeth Bince and Robert Brijder} 



\category{} 

\relatedversion{}

\acknowledgements{We thank three anonymous reviewers for their valuable comments on an earlier version of this paper.}

\nolinenumbers

\begin{document}

\maketitle

\begin{abstract}
Data scientists often rely on operations from linear algebra to analyze large graphs. In order to provide scalable and principled data management systems that natively support linear algebra, a theory is needed that does the heavy lifting under the hood, akin to what relational algebra does for SQL in relational databases. The formal language \langfor, which is an extension of a basic formal language \lang has been proposed as a candidate for such a theory. The expressive power of \langfor is significant, mainly because the order of the rows and columns of matrices is exposed. For graph analytics, however, this order is irrelevant since queries should not depend on the ordering of the vertices used in constructing the adjacency matrix.

We instead extend \lang with an order-independent looping construct that is directly inspired by Chandra's looping, and show that this language can express matrix inversion, determinant, and rank---resolving in this way a question from the literature. We next carry over the nondeterministic witness operator introduced by Vianu and Abiteboul in first-order logic to the setting of matrices. We show that this further increases the expressive power while still being both order-independent and less expressive than \langfor. Finally, we provide empirical evidence that this gap in expressive power can be leveraged for query optimization, supporting in this way another conjecture from the literature.
\end{abstract}

\section{Introduction}
Graph query languages like GQL \cite{GQL_researcherdigest,ISO_GQL} and Cypher \cite{cypher} are not designed to perform large graph analytics or to implement custom graph algorithms. Ideally, a language for graph analytics preserves many of the advantages that query languages like SQL offer: composability, high level of abstraction, amenability to data-independent parallel processing, and query optimizability.

It is well known that nearly all graph algorithms can be naturally formulated in terms of linear algebra on the underlying adjacency matrix \cite{Kepner2016GraphBLAS,KepnerGilbert2011}. For example, PageRank \cite{pagerank} of a graph is simply an eigenvector of a matrix, called the Google matrix, that can be computed from its adjacency matrix. An advantage of using matrices (which includes vectors and scalars as special cases) as the data model is that a graph and the PageRank of a graph can both be seen as instances of a single data model. In this way, PageRank becomes a query in the (composable) language of linear algebra. See \cite{Kepner2016GraphBLAS,KepnerGilbert2011} for examples of many other graph algorithms that can be implemented fully within the matrix data model.

Various proposals of viewing linear algebra as a query language have been considered \cite{BarceloH0S20/LARA,matlang,hutchison,ShaikhhaEMEK20/LAprograms}. We consider the basic formal language \lang \cite{matlang,epla,MunozRiverosVansummeren/LMCS/enum}, which is positioned as a counterpart to relational algebra where the data model is matrices instead of relations. In order to express graph algorithms like Floyd-Warshall all-pairs shortest path algorithm, an extension of \lang called \langfor is considered \cite{epla}. The language \langfor extends \lang with a powerful looping construct that features Chandra-like looping \cite{cfor} together with in-order canonical vector enumeration. While \langfor is a formal language, implementations of \langfor together with a user-facing query language (akin to what SQL is to the relational algebra) has recently appeared \cite{graphAlgEng,graphAlgFound}. As shown in \cite{epla}, the features of the looping construct of \langfor expose the ordering of the row/column indices, resulting in significant expressivity.

In this paper we study the features of the looping construct of \langfor separately. In Section~\ref{sec_EP_cfor} we show that extending \lang with Chandra looping (adapted to the context of matrices) is able to express matrix inversion and determinant, thereby resolving a question from the literature \cite[Section~7]{mql}. The rank can also be expressed if restricted to diagonalizable matrices. In Section~\ref{sec:witness} the obtained language is further extended with a construct called the witness operator that, for each nonzero row, nondeterministically sets all but one nonzero entry to zero. The witness operator is adapted from the eponymous operator studied in the context of first-order logic \cite{witness,nd1}. We show that this language is equivalent to \langfor (assuming multiple variables can be used like in Chandra looping) when restricting to deterministic and order-independent queries (by order-independent we mean independent of the order of the row/column indices). As outlined by Vianu and Abiteboul \cite[Section~7]{nd1}, one of the conjectured advantages of using witness as opposed to a deterministic operator, that always takes a fixed nonzero entry (say, the first), is that this freedom can be leveraged for query optimization strategies. We provide empirical evidence based on synthetic social network graphs that a very basic query optimization strategy based on the nondeterminism of the witness operator can potentially improve execution time.

\section{Preliminaries}

In this section we recall a basic formal language called \lang \cite{matlang} to query a set of matrices using a fixed set of standard and elementary matrix operations.

\vspace{0.6\baselineskip}
\textbf{Syntax.}
The syntax of \lang-expressions is defined by the following grammar:
\begin{align*}
  e &::= M && \text{(matrix variable, $M \in \Var$)} \\
    &\mid\quad \LetIn{M}{e_1}{e_2} && \text{(local binding, $M \in \Var$)} \\
    &\mid\quad \transp{e} && \text{(transpose)} \\
    &\mid\quad \rowdom(e) && \text{(one-vector)} \\
    &\mid\quad \diag(e) && \text{(diagonalization of a vector)} \\
    &\mid\quad e_1 \cdot e_2 && \text{(matrix multiplication)} \\
    &\mid\quad \Apply[f](e_1, \ldots, e_n) && \text{(pointwise
    application, $f : \mathbb{R}^n \rightarrow \mathbb{R}$)}
\end{align*}
where $\Var$ is a countably infinite set of matrix variables. In this paper the choice of $\mathbb{R}$ is not essential and indeed can be replaced by any field $F$ unless explicitly mentioned otherwise.

\vspace{0.6\baselineskip}
\textbf{Types and schemas.}
We recall the type system of \lang. Assume a set of \emph{size symbols}, which intuitively can be viewed as a variable that contains the number of rows or columns of a matrix (cf.\ the semantics below).
A \emph{size term} is either a size symbol or a distinguised symbol, denoted by 1, that is not a size symbol. A \emph{type} is a pair $(s_1, s_2)$ of size terms denoted by $s_1 \times s_2$. A \emph{schema} $\scm$ is a pair $\scm = (\Mnam,\size)$, where $\Mnam \subset \mathcal{V}$ is a finite set of matrix variables and $\size$ is a function that assigns to each matrix variable in $\Mnam$ a type. We extend $\size(M)$ from matrix variables $M$ to expressions $e$ as follows. The \emph{type} of an expression $e$ with respect to the schema $\scm$, denoted by $\ttype(e)$, is defined inductively as follows:
\begin{itemize}
\item $\ttype(M):= \size(M)$ for $M\in\Mnam$;
\item $\ttype(e^T):= s_2 \times s_1$ if $\ttype(e)=s_1 \times s_2$;
\item $\ttype(\rowdom(e)):= s_1 \times 1$ if $\ttype(e)=s_1 \times s_2$;
\item $\ttype(\diag(e)):= s \times s$ if $\ttype(e)=s \times 1$;
\item $\ttype(e_1 \cdot e_2):= s_1 \times s_3 $ if $\ttype(e_1)= s_1 \times s_2$, and $\ttype(e_2)=s_2 \times s_3$;
\item $\ttype(\Apply[f](e_1,\ldots ,e_n)):= \ttype(e_1)$ if $\ttype(e_1) = \ttype(e_i)$ for all $i \in \{1,\ldots,n\}$.
\end{itemize}
An expression $e$ is said to be \emph{well-typed} with respect to $\scm$ if $\ttype(e)$ is defined. In this paper we restrict to well-typed expressions. Therefore, for brevity, by expression we always mean well-typed expression (where the schema $\scm$ under consideration is always clear).

\vspace{0.6\baselineskip}
\textbf{Semantics.}
A \emph{size assignment} $\sigma$ is a function that assigns a natural number to each size term with $\sigma(1)=1$. Following \cite{epla}, an \emph{instance} $\I$ over a schema $\scm$ is a pair $\I = (\sigma,\mat)$, where $\sigma$ is a size assignment and $\mat$ is a function that assigns to each matrix variable $M\in \Mnam$, $\size(M) = (s_1,s_2)$, a $\sigma(s_1)\times \sigma(s_2)$-matrix over $\mathbb{R}$. So, in particular, if $\size(M) = (1,1)$, then $\mat(M)$ is a $1 \times 1$-matrix. For notational convenience, we slightly abuse notation and use $\I(M)$ to denote $\mat(M)$. For an instance $\I$, let $\I[M:=A]$ denote the instance obtained from $\I$ by mapping matrix variable $M$ to matrix $A$. If expression $e$ is well-typed with respect to $\scm$, then the matrix obtained by \emph{evaluating} $e$ over $\I$ is denoted as $\sem{e}{(\I)}$ and is inductively defined as follows:
\begin{itemize}
    \item $\sem{M}(\I) := \I(M)$ for $M \in \Mnam$;
    \item $\sem{\LetIn{M}{e_1}{e_2}}(\I) := \sem{e_2}(\I[M:=B])$ where $B = \sem{e_1}(\I)$;
    \item $\sem{e^T}(\I) := \sem{e}(\I)^T$, where $(\cdot)^T$ denotes the matrix transpose operation;
    \item $\sem{\rowdom(e)}(\I)$ is the column vector of dimension equal to the number of rows of $\sem{e}(\I)$ and having all entries equal to one;
    \item $\sem{\diag{(e)}}(\I)$ is a square matrix with the entries of vector $\sem{e}(\I)$ on its main diagonal (in order) and all other entries $0$;
    \item $\sem{e_1  \cdot  e_2}(\I) = \sem{e_1}(\I) \cdot \sem{e_2}(\I)$;
    \item $\sem{\Apply[f](e_1,\dots,e_n)}(\I) = A$, a matrix of the same dimensions as $\sem{e_1}(\I)$ and\\
    $A_{i,j}=f(\sem{e_1}(\I)_{i,j}, \dots, \sem{e_k}(\I)_{i,j})$.
\end{itemize}
For notational convenience we just use ``$+$'' for matrix addition instead of $\Apply[+]$, as no confusion can arise. It is shown that scalar-matrix multiplication can be expressed in \lang \cite{matlang}, which for convenience we denote simply by ``$\times$''. Note that the let construct can be avoided by repeated substitutions. However, it will be an essential construct when we move to nondeterministic constructs in Section~\ref{sec:witness}. We call the matrix variables appearing in $e$ that are not bound by a let-construct \emph{free}. A \emph{query} over a schema $\scm$ with type $s_1 \times s_2$ is a function that maps each instance $\I = (\sigma, \mat)$ of $\scm$ to a $\sigma(s_1) \times \sigma(s_2)$-matrix. We say that a query $Q$ is \emph{expressed} by $e$ and that $e$ \emph{induces} $Q$ if $Q(\I)=\sem{e}(\I)$ for all instances $\I$ over $\scm$.

\begin{example}[Trace]\label{ex:trace}
     The trace of a square matrix $A$, denoted by $\mathsf{tr}(A)$ and defined as the sum of its diagonal elements, can be expressed by the \lang-expression $e_{\mathsf{tr}} := \rowdom(M)^T \cdot \Apply[\cdot](M,{e_{\mathsf{id}}(M)}) \cdot \rowdom(M)$, where instances $\I$ map matrix variable $M$ to $A$, $e_{\mathsf{id}} := \diag(\rowdom(M))$, and ``$\cdot$'' within the $\Apply$ denotes (point-wise) multiplication. Indeed, since $e_{\mathsf{id}}$ obtains the identity matrix $I_n$ where $n$ is the dimension of $A$, $\Apply[\cdot](M,{e_{\mathsf{id}}(M)})$ sets all off-diagonal entries to zero. Therefore, $e_{\mathsf{tr}}$ is the $1 \times 1$-matrix containing the sum of all diagonal elements.

     For an expression $e'$, we write $e_{\mathsf{tr}}(e')$ to denote $\LetIn{M}{e'}{e_\mathsf{tr}}$ where $M$ is understood to be not appearing in $e'$. Similarly, we define $e_{\mathsf{id}}(e')$.
\end{example}

Recall that the \emph{adjacency matrix} $A$ of a graph $G = (V,E)$ with $V$ is the $n \times n$-matrix $A$ where $A_{i,j}$ is 1 if $(v_i, v_j) \in E$ and 0 otherwise, for some fixed linear ordering $v_1, \ldots, v_n$. While it is customary to call $A$ \emph{the} adjacency matrix of $G$, one should take into account that $A$ is only fixed with respect to a fixed linear ordering of the vertices. In this paper by ``graph'' we mean directed graph with possibly self-loops. Through the adjacency matrix representation, \lang can be seen as a query language for graphs as follows. A \emph{graph schema} is a schema $\scm = (\Mnam, \size)$ where for all $M \in \Mnam$, $\size(M)=(s_1,s_2)$ implies $s_1 = s_2$. A \emph{graph instance} $\I$ over a graph schema $\scm$ is an instance such that $\I(M)$ is the adjacency matrix of a graph for every $M \in \Mnam$. Then a \emph{graph query} over a graph schema $\scm$ is a function that maps each graph instance $\I$ over $\scm$ to a matrix. A \lang expression $e$ \emph{expresses} the graph query $Q$ if $\sem{e}(\I)=Q(\I)$, for every graph instance $\I$ over $\scm$. For example, $\mathsf{tr}(A^k)$, which is well known to be equal to the number of closed walks of length $k$ in $G$, is expressible in \lang by Example~\ref{ex:trace}.

\section{Extending \texorpdfstring{\lang}{MATLANG} with an iteration construct}

\subsection{\texorpdfstring{\langfor}{for-MATLANG}}

We now recall \langfor \cite{epla}, which is an extension of \lang by the following looping construct:
\[
\mathsf{for}\ v, X=e_1 \ . \ e_2
\]
where $v, X \in \Var$. We do not fully recall the typing and semantics from \cite{epla}, but instead give an intuitive description together with an example. Let $\scm = (\Mnam, \size)$ be a schema with $\size(v) = s \times 1$ for some $s$. For an instance $\I = (\sigma,\mat)$ over $\scm$, $X$ is initialized to $\sem{e_1}(\I)$ and then $e_2$ is executed $\sigma(s)$ times where after each iteration, $X$ is updated with the matrix produced by $e_2$. During the $k$-th iteration ($k \in \{1, \ldots, \sigma(s)\}$), $v$ is assigned the $k$-th canonical vector $b_k$ of dimension $\sigma(s)$, that is, the vector that has value $1$ at the $k$-th entry and $0$ elsewhere. 

As an illustration, consider the Floyd-Warshall algorithm (see Algorithm~\ref{alg:FloydWarshallPseudo}) to compute all-pair shortest path lengths for an adjacency matrix $A$, which serves as a motivating example in \cite{epla}. Here we are represent non-existence of paths between two vertices by the number of vertices $n$.
\begin{algorithm*}
    \caption{Pseudo-code of the Floyd-Warshall algorithm}
    \begin{algorithmic}
        \For{$i=1,\ldots,n$}
            \For{$j=1,\ldots,n$}
                \If{$i \neq j$ \textbf{and} $A_{i,j} = 0$}
                    \State $A_{i,j} = n$
                \EndIf
            \EndFor
        \EndFor
        \For{$k=1,\ldots,n$}
            \For{$i=1,\ldots,n$}
                \For{$j=1,\ldots,n$}
                    \State $A_{i,j}= \min(A_{i,j},A_{i,k} + A_{k,j})$
                \EndFor
            \EndFor
        \EndFor
    \end{algorithmic}
    \label{alg:FloydWarshallPseudo}
\end{algorithm*}

Algorithm~\ref{alg:FloydWarshallPseudo} can be straightforwardly expressed in \langfor (recall that $s \times A$ denotes pointwise multiplication of matrix $A$ with a scalar $s$) \cite{epla}, where $M$ is the matrix variable that is mapped to $A$ in the instance:
\[
\begin{array}{l}e_{\mathsf{FW}}:=
\LetIn{n}{\rowdom(M)^T \cdot \rowdom(M)}{\\\qquad
   \mathsf{for} \ v_k, X_1=\Apply[f](M, e_{\mathrm{id}}(M), n \times \Apply[1](M))\ .\\
     \hspace{1.3cm} \mathsf{for} \ v_i, X_2\ .\ X_2+{}\\
\hspace{1.8cm} \mathsf{for} \ v_j,X_3\ .\ X_3+ \Apply[\min]\bigl(v_i^T \cdot X_1 \cdot v_j, v_i^T \cdot X_1 \cdot v_k + v_k^T \cdot X_1 \cdot v_j \bigr) \times (v_i \cdot v_j^T)}
\end{array}
\]
where $e_{\mathrm{id}}$ is taken from Example~\ref{ex:trace}, $\min(x,y)$ is the function that obtains the minimum of $x$ and $y$, $1(x)$ equals $1$ for all $x$, and $f(x,y,z)$ equals $z$ when $x = y = 0$ and $x$ otherwise.

Note that in this expression, canonical vectors are used to process every entry of the matrix in order: e.g., the subexpression $v_i^T \cdot X_1 \cdot v_k$ that retrieves element $A_{i,k}$.

A \langfor expression might rely on the fact that the canonical vectors are generated in order (first $b_1$, then $b_2$, etc.). In other words,  \langfor exposes the linear ordering of the rows and columns of a matrix. It is well known from finite model theory, see, e.g., \cite[Chapter~5]{libkinorder}, that the availability of a linear ordering on the domain adds significant expressive power, even when restricting to queries that are invariant under this ordering. Indeed, the known expressivity results of \langfor explicitly rely on this linear ordering information (cf.\ matrix $S_{\leq}$ in \cite{epla}) to model a bounded Turing machine. However, from the perspective of graphs, no query should depend on the ordering of the vertices of a graph. For instance, there should be no concept of a ``first'' or ``last'' vertex.

So, while the availability of canonical vectors allows one to straightforwardly model how matrix/graph algorithms are typically implemented using imperative programming, it forces a sequential execution (with a fixed order) in implementations of this looping construct.

\subsection{\texorpdfstring{$\clang$}{cfor-MATLANG}}\label{ssec:cforML}

We now consider an extension of \lang with a simple iterative construct, inspired by Chandra \cite{cfor}, and call this language $\clang$ (``c'' standing for Chandra). This looping construct is different from that of \langfor in two ways: the canonical vectors are dropped, but we allow multiple variables to hold the data produced by each iteration. This latter feature, called \emph{simultaneous induction} in the context of first-order logic \cite[Chapter~8]{simind}, is present in Chandra's loop. The language $\clang$ extends \lang such that an expression $e$ can now also be of the form:
\[
\mathsf{cfor}\ Y_1=f_1, \ldots, Y_n=f_n \ .\ e_1, \ldots, e_n
\]
where $Y_1, \ldots, Y_n \in \Var$. Intuitively, the $Y_i$'s are initialized by the results of the $f_i$ expressions, and then $\sigma(s_{n,1})$ iterations, with $\size(Y_n) = s_{n,1} \times s_{n,2}$, take place where in each iteration the $Y_i$'s are updated with the result of the $e_i$ expressions. The output of the loop is the matrix assigned to $Y_1$. Note that, similar to the loop of \langfor, the output variable ($Y_1$) is (in general) different from the variable ($Y_n$) that describes the number of iterations. More precisely, the semantics of $\mathsf{cfor}$ is defined as follows. Let $\I$ be an instance over $\scm = (\Mnam,\size)$. Let $A_{Y_i,0} := \llbracket f_i \rrbracket(\mathcal{I})$ for $i \in \{1,2,\dots,n\}$ and, for $k \in \{1,\ldots,m\}$ where $m = \sigma(s_{n,1})$ is the number of rows of $A_{Y_n,0}$, $A_{Y_i,k} := \sem{e_i}(\mathcal{I}[Y_j := A_{Y_j,k-1} \text{ for all } j \in \{1,\ldots,n\} ])$. Then $\sem{ \mathsf{cfor}\ Y_1=f_1, \ldots, Y_n=f_n\ .\ e_1, \ldots, e_n}(\mathcal{I}) := A_{Y_1,m}$.

The type $\type_\scm (e)$ of expression $e$ above is defined as $\type_\scm(e_1)$ if $\type_\scm(e_i) = \type_\scm(f_i) = \type_\scm(Y_i)$ for all $i \in \{1,\dots,n\}$. Again, a $\clang$ expression $e$ is \emph{well-typed} over $\scm$ if its type is defined; again, for brevity, by ``expression'' we mean well-typed expression.

We illustrate $\mathsf{cfor}$ through an example.

\begin{example}[Transitive closure]\label{ex:TC}
    The reflexive-transitive closure of a graph $G$ with $n$ vertices is the graph with the adjacency matrix obtained from $I_n+A+\ldots +A^n$ (where $I_n$ is again the identity matrix of dimension $n$ and $A$ the adjacency matrix of $G$) by replacing all non-zero values by $1$. Since $I_n+A\cdot(I_n+A+\dots+A^i)=I_n+A+\dots+A^{i+1}$ for all $i$, the reflexive-transitive closure can be expressed in $\clang$ as follows (for all instances where $M$ is mapped to $A$):
    \[\begin{array}{l}
        \mathsf{let} \ Y = ( \mathsf{cfor} \ X=e_{\mathsf{id}}(M) \ . \ e_{\mathsf{id}}(M)+M\cdot X) \  \mathsf{in} \Apply[f](Y)
    \end{array}\]
    where $f(x)$ is defined to be $1$ if $x \neq 0$ and $0$ otherwise, and $e_{\mathsf{id}}$ is defined as in Example~\ref{ex:trace}.
\end{example}

Since transitive closure is not expressible in \lang, we have the following corollary to Example~\ref{ex:TC}.
\begin{corollary} \label{expML}
    $\clang$ is strictly more expressive than \lang (also when restricting to graph queries).
\end{corollary}

We remark that \lang together with the ability to compute the transitive closure of a graph, can also express checking graph connectedness and testing for bipartiteness of graphs \cite{matlang}. Therefore, these queries are expressible in $\clang$ too.

In contrast to \langfor, no linear ordering of the row/column indices is exposed in \clang. In other words, \clang can be defined for the data model where matrices $A$ are defined as arbitrary functions $X \times Y \to \mathbb{R}$, where $X$ and $Y$ are finite sets, as opposed to cases where $X = \{1,\ldots,m\}$ and $Y = \{1,\ldots,n\}$ for some $m$ and $n$. While this is intuitively straightforward, we give a proof in Lemma~\ref{order_independent} of the Appendix for an extension of $\clang$ defined in Section~\ref{sec:witness}. Since \langfor can, for e.g., express the query that obtains the first element $A_{1,1}$ of a matrix \cite{epla}, \langfor cannot be defined for this more general notion of a matrix.

\section{Expressive power of \texorpdfstring{$\clang$}{cfor-MATLANG}}
\label{sec_EP_cfor}

It is conjectured \cite[Section~7]{mql} that \lang along with an adaptation of Chandra's looping construct to the setting of \lang, which takes the form of $\clang$ in this paper, is not sufficient to express matrix inversion. In this section, we show that, in fact, $\clang$ can express matrix inversion. The Faddeev–LeVerrier algorithm (also called Frame–Faddeev algorithm) \cite{leverrier1840variations}, see also, e.g., \cite{invformula,LeverrierFaddeevProof}, turns out to be key.

\begin{proposition}[Faddeev–LeVerrier algorithm]\label{inverseprop}
    Let $A$ be an $n \times n$-matrix, and let $B_k:=A B_{k-1}+c_kI_n$ with $c_k:=-\frac{1}{k}\mathsf{tr}(A B_{k-1})$ for $k \in \{1,\dots,n\}$, $B_0:=I_n$, and $c_0:=1$. Then $p(x)=\sum_{k=0}^nc_kx^{n-k}$ is the characteristic polynomial of $A$. Moreover, if $A$ is invertible, then $A^{-1}=-\frac{1}{c_n}B_{n-1}$.
\end{proposition}
\begin{algorithm*}
\caption{Faddeev–LeVerrier algorithm to compute the determinant of an $n \times n$-matrix $A$.}
\label{alg_determinant}
\begin{algorithmic}
\State $B_{\mathsf{ret}} = I_n$
\State $m=1$
\For{$k=1,\ldots,n$}
    \State $c=-\frac{1}{k} \cdot \operatorname{tr}(A \cdot B_{\mathsf{ret}})$
    \State $B_{\mathsf{ret}} = A \cdot B_{\mathsf{ret}}+ c \times I_n$
    \State $m=-1 \cdot  m$
\EndFor
\State \Return $m \cdot c$
\end{algorithmic}
\end{algorithm*}

Using Proposition~\ref{inverseprop} we obtain that the determinant and inverse are expressible in $\clang$.

\begin{example}[Determinant of a matrix]\label{ex:det}
The determinant $\det(A)$ of an $n \times n$-matrix $A$ is equal to $(-1)^n c_n$, where $c_n$ is the constant term of the characteristic polynomial of $A$, see, e.g., \cite[Theorem~9.65]{axler1997linear}. By Proposition~\ref{inverseprop} we therefore have that $\det(A)$ can be computed by Algorithm~\ref{alg_determinant}. Algorithm~\ref{alg_determinant} can be translated directly to the following $\clang$ expression where the determinant is given by variable $\det$. 
\[ 
\begin{array}{l}
     \mathsf{cfor} \ \det =1_M, \ k=1_M,\  m=-1 \times 1_M, \ B_{\mathsf{ret}}=e_{\mathsf{id}}(M) \ .\\
     \hspace{1cm} m \cdot c_{k,M,B_{\mathsf{ret}}},\ k + 1_M, \ -1 \times m, \ M \cdot B_{\mathsf{ret}} + (c_{k,M,B_{\mathsf{ret}}} \times e_{\mathsf{id}}(M))
\end{array}
\]
where for all instances $\I$, $M$ is mapped to $A$, $1_M := \rowdom(\rowdom(M)^T)$ (the $1 \times 1$-matrix containing the value 1), $c_{k,M,B_{\mathsf{ret}}} := -1 \times \Apply[/](e_{\mathsf{tr}}(M \cdot B_{\mathsf{ret}}),k)$, and both $e_{\mathsf{id}}$ and $e_{\mathsf{tr}}$ are defined as in Example~\ref{ex:trace}. Note that, in contrast to Algorithm~\ref{alg_determinant}, in this expression $m$ is initialized to $-1$ to ``fix'' the fact that the last update of $m$ is (by the semantics of the loop) not propagated to $\det$.
\end{example}
\begin{example}[Inverse of matrix] By Proposition~\ref{inverseprop}, the inverse of an invertible matrix $A$ is given by Algorithm~\ref{alg_inverse}, which translates directly to the following $\clang$ expression $e_{\mathsf{inv}}$:
    \[
    \begin{array}{l}
     \mathsf{let} \ B = \Bigl(\mathsf{cfor} \ B_{\mathsf{prev}}=e_{\mathsf{id}}(M), \ k=1_M, \ B_{\mathsf{ret}}=e_{\mathsf{id}}(M) \ . \\
     \hspace{2cm} B_{\mathsf{ret}}, \  k+1_M, \ M \cdot B_{\mathsf{ret}} + (c_{k,M,B_{\mathsf{ret}}} \times e_{\mathsf{id}}(M)) \Bigr)
    \\ \mathsf{in} \ \Bigl(\Apply[/](\rowdom(M)^T \cdot \rowdom(M),e_{\mathsf{tr}}(M \cdot B)) \times B \Bigr)
  \end{array}
  \]
  where, for all instances $\I$, $M$ is mapped to $A$, and $1_M$, and $c_{k,M,B_{\mathsf{ret}}}$ are as in Example~\ref{ex:det}.
\end{example}
Matrix inversion is known to not be expressible in \lang \cite[Theorem~5.3]{matlang}, this query is another witness that \clang is strictly more powerful than \lang. It is shown in \cite[Example~5.1]{matlang} that \lang extended with matrix inversion allows one to express PageRank. Therefore, PageRank is expressible in \clang too.

\begin{algorithm*}
\caption{Faddeev–LeVerrier algorithm for computing the inverse of $A$}\label{alg_inverse}
\begin{algorithmic}
\State $B_{\mathsf{prev}} = I_n$
\State $B_{\mathsf{ret}} = I_n$
\For{$k=1,\ldots,n$}
    \State $B_{\mathsf{prev}}=B_{\mathsf{ret}}$
    \State $c=-\frac{1}{k} \times \operatorname{tr}(A \cdot B_{\mathsf{ret}})$
    \State $B_{\mathsf{ret}} = A \cdot B_{\mathsf{ret}}+ c \times I_n$
\EndFor
\State \Return $\frac{n}{\operatorname{tr}
(A \cdot B_{\mathsf{prev}})}\times B_{\mathsf{prev}}$
\end{algorithmic}
\end{algorithm*}

\begin{example}[Matrix rank] 
Recall that a square matrix $A$ is \emph{diagonalizable} (in $\mathbb{C}$, and, in general, in an algebraically closed extension of the field under consideration) if there is an invertible matrix $Q$ and a diagonal matrix $D$ (both over $\mathbb{C}$) such that $A = Q^{-1} D Q$. Let $A$ be diagonalizable. Then the rank of $A$ can be obtained from its characteristic polynomial $p(x)$ as follows. Since $A$ is diagonalizable, the algebraic multiplicities and the geometric multiplicities coincide for every eigenvalue of $A$ \cite[Chapter~5]{anton1994elementary}. Recall that the geometric multiplicity of a scalar $\lambda$ is $n$ minus the rank of the matrix $A - \lambda I_n$, which for the case $\lambda = 0$ is exactly $n$ minus the rank of $A$. The algebraic multiplicity of $\lambda$ in $A$ is the multiplicity of a root of the characteristic polynomial $p(x)$ of $A$. For the case $\lambda = 0$ this is the value $i$ such that the coefficient of the term with exponent $i$ in $p(x)$ is nonzero and the coefficients of all terms with lower exponent are zero. So, if $A$ is diagonalizable, then $n-i$ is the rank of $A$. Writing $p(x)=\sum_{k=0}^n c_k x^{n-k}$, the rank of $A$ is the highest value $k$ such that $c_k$ is nonzero, cf.\ Algorithm~\ref{alg_rank}, which translates straightforwardly into a \clang expression $e_{\mathsf{rank}}$ as follows:

\[\begin{array}{l}
    \mathsf{cfor} \ r= 0 \cdot 1_M, \ k= 1_M, \ B=e_{\mathsf{id}}(M)  \ . \\
     \hspace{0.7cm} \Apply[f] \bigl (c_{k,M,B}, k, r), \ k+1_M, \ M \cdot B + \bigl (c_{k,M,B} \bigr ) \times e_{\mathsf{id}}(M) 
\end{array},\]
where $f(x,y,z)$ is the function that returns $y$ if $x$ is nonzero and $z$ otherwise.

For an arbitrary matrix $A$ over $\mathbb{C}$, (1) $A^*A$ is diagonalizable since it is Hermitian \cite[Chapter~7]{anton1994elementary} and (2) $\mathrm{rank}(A)=~\mathrm{rank}(A^*A)$ \cite[Chapter~0]{horn2012matrix}, where $A^*$ is the conjugate transpose of $A$. Note that $A^*$ is obtained in \lang by applying the complex conjugation function pointwise on $A^T$. Therefore, to compute the rank of an arbitrary matrix $A$ over $\mathbb{R}$, it suffices to apply the above argument to matrix $A^*A$. We remark that this trick of using $A^*A$ instead of $A$ does not generalize to all fields $F$.
\end{example}

\algrenewcomment[1]{\textit{$\triangleright$ #1}}
\begin{algorithm*}
\caption{Pseudo-code for computing the rank of a diagonalizable matrix $A$}
\label{alg_rank}
\begin{algorithmic}
\State $r=0$
\For{$k=1,\ldots,n$}
    \State \Comment{compute $c$ as in Algorithm~\ref{alg_determinant}}
    \State $\mathsf{if} \ c\neq 0:$
    \State $\hspace{0.5cm} r=k$
\EndFor
\State \Return $r$
\end{algorithmic}
\end{algorithm*}
Note that for \emph{fixed} input size, one can unroll each $\mathsf{cfor}$ loop in a \clang-expression, thereby collapsing expressivity to \lang. We refer to the Appendix for a proof.

\begin{lemma} \label{equivalence_lemma}
Let $\scm = (\Mnam,\size)$ be a schema and $\sigma$ be a size assignment.  For any \clang expression $e$, there exists a \lang-expression $e'$ such that $\sem{e}(\I) = \sem{e'}(\I)$ for all instances $\I = (\sigma, \mat)$ over $\scm$.
\end{lemma}

We say that an expression $e$ over schema $\scm$ having exactly one free variable $M$ is a \emph{sentence} if $\ttype(e) = 1 \times 1$ \cite{LAongraphs}. For a matrix query language $\mathcal{L}$, we say that graphs $G$ and $H$ are $\mathcal{L}$-equivalent, denoted by $G \equiv_{\mathcal{L}}H$, if for all sentences $e$ over $\scm$ in $\mathcal{L}$, $\sem{e}(\I_G) = \sem{e}(\I_H)$, where $\I_G$ ($\I_H$, resp.)\ is the instance of $\scm$ mapping matrix variable $M$ to the adjacency matrix of $G$ ($H$, resp.).

As a corollary to Lemma~\ref{equivalence_lemma}, we obtain the following.
\begin{corollary}
    Let $G$ and $H$ be graphs. Then $G \equiv_{\lang}H$ if and only if $G \equiv_{\clang} H$.
\end{corollary}

A sentence $e$ over graph schema $\scm$ \emph{detects the existence of} a graph $H$ if for any graph instance $\I$ over $\scm$, the $1 \times 1$-matrix $\sem{e}(\I)$ has a non-zero value if and only if there is an induced subgraph of $G$ isomorphic to $H$. We use Lemma~\ref{equivalence_lemma} to obtain that, unlike \langfor \cite[Example~3.3]{epla}, \clang cannot detect the existence of four-cliques.

\begin{proposition}\label{prop:clang_no_4clique}
    There is no sentence in \clang that detects the existence of a four-clique.
\end{proposition}

\begin{proof}
Assume to the contrary that there exists a \clang-sentence $e$ over some graph schema $\scm=(\Mnam, \size)$ having exactly one free variable $M$ that detects the existence of a four-clique. 

By \cite[Theorems~9.2 and 9.4]{LAongraphs}, for arbitrary undirected graphs $G_1$ and $G_2$ with the same number of vertices, we have that $G_1$ and $G_2$ cannot be distinguished by the 2-dimensional Weisfeiler-Lehman algorithm if and only if $G_1$ and $G_2$ are \lang-equivalent.

Let $\sigma$ be a size assignment with $\sigma(s) = 16$ where $\size(M) = s \times s$. By Lemma~\ref{equivalence_lemma} there exists a \lang-sentence $e'$ such that for all instances $\I = (\sigma, \mat)$ 
(note the use of the same $\sigma$), $\sem{e'}(\I)$ is non-zero if and only if the graph $G$ with adjacency matrix $\I(M)$ has a four-clique as an induced subgraph. It is well known, see, e.g., \cite[Theorem~4.2]{boscaratto2025hyperset} and \cite{WeisfeilerLehmanalg}, that the $4 \times 4$ Rook's Graph $G_1$ and the Shrikhande Graph $G_2$, both having 16 vertices, cannot be distinguished by the 2-dimensional Weisfeiler-Lehman algorithm, while the former has four-cliques and the latter has none. This together with the result from \cite[Theorems~9.2 and 9.4]{LAongraphs} detailed above contradicts the existence of $e'$, and therefore of $e$.
\end{proof}

\section{Deterministic graph queries using nondeterminism}\label{sec:witness}

As articulated well in \cite[Section~2]{nd1}, requiring determinism of query languages can lead to undesired expressive power and data independence violations, that is, leakage of implementation details of the storage layer to the conceptual layer. For example, encoding a graph as a binary table of vertex identifiers allows one to query the ``first'' vertex (the one with lowest ID) of a graph, which is typically an undesired/nonsensical query. Following \cite{nd1}, it makes sense to just be able to (nondeterministically) query \emph{a} vertex, not necessarily the first one. Extending languages with nondeterministic language constructs can increase the expressive power even when restricted to deterministic queries, since it can, for example, be used to compute the parity of the number of tuples in a relational database \cite[Section~2]{nd1}. In this section, we carry over a nondeterministic construct defined from the context of first-order logic to the context of matrices, and show that it allows one to express various deterministic queries without escalating expressivity, that is, without exposing a linear ordering of vertices.

\subsection{Witness operator}
In the context of first-order logic, the witness operator $(\mathsf{W}_y)$ \cite[Section~5]{witness} when applied to a relation instance $r(x,y)$, obtains a relation instance $(\mathsf{W}_y(r))(x,y)$ such that for each $x$, a ``witness'' $y$ is chosen. 
We do not give a full definition of the witness operator here, but we illustrate it using an example. (Because of space restrictions, tables in this example are depicted horizontally).

Consider the following relation instance:
\[
r = \begin{array}{|c||c|c|c|}
     \hline
     x & 0 & 1 & 1  \\
     \hline
     y & 0 & 0 & 2\\
     \hline
\end{array}
\]
Then $\mathsf{W}_y(r) \subseteq r$ is defined as a relation instance where exactly one tuple is nondeterministically chosen from $s_a = \{ (a, b) \in r \mid \text{for some } b \}$ for every value $a$ appearing in the $x$-column of $r$. In this example, $\mathsf{W}_y(r)$ therefore obtains one of the following relation instances:\\[1ex]
$r_1 = \begin{array}{|c||c|c|}
     \hline
     x & 0 & 1   \\
     \hline
     y & 0 & 0 \\
     \hline
\end{array}$, $r_2 = \begin{array}{|c||c|c|}
     \hline
     x & 0 & 1   \\
     \hline
     y & 0 & 2 \\
     \hline
\end{array}$.\\[1ex]

We now illustrate using this example that the witness operator has a natural interpretation in the more general setting of semiring semantics \cite{green2007provenance} and in particular in the setting of matrices or linear algebra.
Let $\mathbb{B}=\{\text{T},\text{F}\}$ be the Boolean semiring, and let $r \subseteq \mathrm{adom}^n$ be a relation instance. Then the \emph{boolean representation} of $r$ is a function $b_r: \mathrm{adom}^n \rightarrow \mathbb{B}$ such that $b_r(t)=T$ if and only if $t \in r$. For the above example, the boolean representation of $r$ is the following:
\[
b_r=\begin{array}{|c||c|c|c|c|c|c|c|c|c|}
\hline
     x& 0 & 0 & 0 & 1 & 1 & 1 & 2 & 2 & 2 \\
     \hline
     y&0 & 1 & 2 & 0 & 1 & 2 & 0 & 1 & 2 \\
     \hline
     \hline
     \mathbb{B} & \text{T} & \text{F}& \text{F}& \text{T}& \text{F}& \text{T}& \text{F}& \text{F}& \text{F}\\
     \hline
\end{array}.
\]
If $\mathrm{adom}$ is linearly ordered, then the boolean representation of binary (unary, nullary, resp.)\ relation instances can be represented as matrices (vectors, scalars, resp.)\ in the obvious way, see as follows for our example:
    \[
    M(b_r)= \bordermatrix{
      & 0 & 1 & 2 \cr
    0 & \text{T} & \text{F} & \text{F} \cr
    1 & \text{T} & \text{F} & \text{T} \cr
    2 & \text{F} & \text{F} & \text{F} \cr
    }, \quad
    M(b_{r_1}) =
\bordermatrix{
       & 0 & 1 & 2 \cr
    0 & \text{T} & \text{F} & \text{F} \cr
    1 & \text{T} & \text{F} & \text{F} \cr
    2 & \text{F} & \text{F} & \text{F} \cr
    }, \text{ and } \
M(b_{r_2}) = \bordermatrix{
      & 0 & 1 & 2 \cr
    0 & \text{T} & \text{F} & \text{F} \cr
    1 & \text{F} & \text{F} & \text{T} \cr
    2 & \text{F} & \text{F} & \text{F} \cr
    }.
    \]
In the setting of matrices, the witness operator picks exactly one $T$-value per row (if there is such a value). The boolean representation extends naturally from set semantics to bag semantics (where we use the natural number semiring $\mathbb{N}$ instead of $\mathbb{B}$) or semiring semantics in general where we allow arbitrary semirings. In the setting of semirings, witness picks a non-zero entry (if there is a non-zero entry) per row. This leads us to define the  witness operator for the setting of matrices.

Instead of defining the witness operator as a single nondeterministic output, for theoretical analysis, we define it as the set of all possible outputs. Let $A$ be an $m\times n$ matrix. A function $f: \{1,\ldots,m\} \rightarrow \{1,\ldots,n\}$ is a \emph{witness function} of $A$, if, for all $i \in \{1,\ldots,m\}$, $A_{i,f(i)}\neq 0$ if the $i$-th row of $A$ has a nonzero entry and $f(i)$ is arbitrary otherwise. We define $\mathsf{W}(A) := \{A^f \mid f\text{ is a witness function of } A\}$, where $(A^f)_{i,j}$ is $A_{i,j}$ if $j=f(i)$ and $0$ otherwise. The elements of $\mathsf{W}(A)$ are called \emph{witnesses} of $A$. Note that in an implementation, only one among these witnesses is chosen non-deterministically. We observe that a deterministic version of this operator, where the \emph{first} (instead of an arbitrary) nonzero entry is chosen, is considered in \cite{graphAlgFound}.

The language obtained by extending \clang with the witness operator is denoted by \Wclang. In order to define the nondeterministic semantics of \Wclang, we modify the semantics of \clang in the obvious way such that the output is a \emph{set} of matrices instead of a single matrix. For example, $\sem{e^T}(\I) = \{A^T \mid A \in \sem{e}(\I)\}$.
For the witness operator, we define $\sem{\mathsf{\mathsf{W}}(e)}(\I) := \bigcup_{A \in \sem{e}(\I)} \mathsf{\mathsf{W}}(A)$ and $\ttype(\mathsf{W}(e)):=\ttype(e)$.

With nondeterministic semantics, we also (need to) redefine the notion of a query in the obvious way: a \emph{query} over $\scm$ is a function that maps each instance $\I$ of $\scm$ to a \emph{set} of matrices. A \emph{graph query} is similarly defined in the nondeterministic setting. A (graph) query $Q$ is then called \emph{deterministic} if $Q(\I)$ is always a singleton.

\subsection{Expressive power of \texorpdfstring{\Wclang}{Wcfor-MATLANG}}

If a query does not depend on the linear order of row/column indices, then it is called order-independent. This is made precise as follows.
\begin{definition}
    A query $Q$ over schema $\scm = (\Mnam, \size)$ with type $s_1 \times s_2$ is \emph{order-independent} if for all instances $\I = (\sigma, \mat)$ over $\scm$ and for all functions $\rho$ that map size terms $s$ to permutation matrices $\rho(s)$ of dimension $\sigma(s)$, we have that $Q(\I')=\{\rho^{-1}(s_1)A\rho(s_2) \mid A \in Q(\I)\}$ where $\I'$ is the instance over $\scm$ such that for all $M \in \Mnam$, $\I'(M)=\rho^{-1}(s) \I(M) \rho(s')$ where $\size(M)=(s,s')$.
\end{definition}

For graph queries, order-independence is a desirable property as a query should not depend on the ordering of the vertices that was used to construct its adjacency matrix. Therefore, when performing linear algebra on adjacency matrices one is usually only interested in those outcomes that are order-independent. An example of an operation in linear algebra that is \emph{not} order-independent is lower-upper (LU) decomposition of a matrix $A$, see, e.g., \cite[Chapter~4]{LUdecomp}: factoring $A$ as a product $LU$ of a lower-triangular matrix $L$ and an upper-triangular matrix $U$. More precisely, the queries $Q_L$ and $Q_U$ that map $A$ to $L$ and $U$, respectively, are not order-independent (indeed, $P^{-1} U P$ is not necessarily upper triangular for a permutation matrix $P$). Even though LU decomposition is not order-independent, it can of course be useful to perform this decomposition on adjacency matrices as an intermediate step within a larger algorithm that \emph{is} order-independent (as a query).

By the design of \Wclang, it can, unsurprisingly, only express order-independent queries. The proof is in the Appendix.
\begin{lemma}
\label{order_independent}
Every query expressible in \Wclang is order-independent.
\end{lemma}

Let us denote the natural extension of \langfor with simultaneous induction as $\sifor$. In this way, the for-loop takes the form
\[
\mathsf{for} \ v,X_1=f_1,\dots , X_n=f_n \ . \ e_1, \dots ,e_n,
\]
with the semantics as expected.

We now turn to the main result of this section, which characterizes the expressivity of \Wclang for deterministic queries.
\begin{theorem}\label{thm:char_wclang}
    A deterministic query $Q$ over schema $\scm$ is expressible in \Wclang if and only if $Q$ is order-independent and expressible in $\sifor$.
\end{theorem}
\begin{proof}
     Let $\scm=(\Mnam,\size)$. We first show the only-if direction. Assume that $Q$ is expressible in \Wclang, then it is shown in the appendix that $Q$ is order-independent (Lemma~\ref{order_independent}). Let $e$ be a \Wclang expression that expresses $Q$. It remains to be proven that there exists a $\sifor$ expression $e'$ such that $\sem{e}(\I)=\sem{e'}(\I)$, for all instances $\I$ over $\scm$.

    Since every language construct of \Wclang other than the witness is part of \sifor (the looping construct of \sifor simulates the looping construct of \Wclang by setting the size assignment of $v$ equal to that of $X_n$ and otherwise ignoring the canonical vectors), it suffices to consider the case where $e$ is of the form $\mathsf{W}(e_1)$. By induction, there is a $\sifor$ expression $e_1'$ such that for all instances $\I$ over $\scm$, $\sem{e_1'}(\I)=\sem{e_1}(\I)$.

    Consider the following $\sifor$ expression:
    \[\begin{aligned}
        & e':= \mathsf{let} \ M = e_1' \ \mathsf{in} \ \bigl(\mathsf{for} \ v,X \ .\ X+ \Apply[f^*](X \cdot \Apply[1](M) \cdot \diag(v),M \cdot \diag(v)) \bigr)
    \end{aligned}\]
    where $f^*(x,y)$ is $y$ if $x=0$ and $0$ otherwise.
    Let $\I$ be an instance over $\scm$.
    Since $e'$ is a $\sifor$ expression, $\sem{e'}(\I)$ is a singleton and is equal to the matrix obtained when the witness operator chooses the first non-zero element from each row.
    Therefore $\sem{e'}(\I) \subseteq \sem{e}(\I)$.

    Since $Q$ is deterministic, $\sem{e}(\I)$ is a singleton, therefore, we have $\sem{e'}(\I) = \sem{e}(\I)$.

    We now show the if direction. Assume that $Q$ is both order-independent and expressible in $\sifor$. Then there exists a $\sifor$ expression $e$ such that $Q(\I)=\sem{e}(\I)$, for all instances $\I$ over $\scm$. 

    Let us define the \Wclang expression $\Upsilon(e)$ by induction on the structure of $e$. The definition of $\Upsilon(e)$ ``copies'' the structure of $e$ for every construct except the loop construct. So, for example, if $e = e_1^T$, then $\Upsilon(e) = \Upsilon(e_1)^T$. We now define $\Upsilon$ for the loop construct, i.e., the case where $e = \mathsf{for} \ v,X_1=f_1,\dots , X_n=f_n \ . \ e_1, \dots ,e_n$. In this case we define
\[
\begin{array}{l}
\Upsilon(e) := \mathsf{cfor}\ X_1=\Upsilon(f_1), \dots, X_n=\Upsilon(f_n), X_{n+1}=\mathsf{cs}_s, v = \Apply[g](\mathsf{cs}_s) \ . \\
\hspace{2.5cm} \Upsilon(e_1), \dots, \Upsilon(e_n), X_{n+1}-\rowdom(v), \Apply[g](X_{n+1}-\rowdom(v)),
\end{array}
\]
where $g(x)$ equals $1$ if $x=1$ and $0$ otherwise, and both $X_{n+1}$ and $\mathsf{cs}_s$ are matrix variables with $\size(X_{n+1}) = \size(\mathsf{cs}_s) = \size(v) = s \times 1$ that are assumed to not appear in $e$.

Let $C$ be the set of matrix variables $v$ of $e$ that are assigned to canonical vectors in one of the loops of $e$ (i.e., $\mathsf{for} \ v, \ldots$ appears in $e$). Let $Z = \{ s \mid \size(v) = s \times 1 \text{ for some } v \in C \}$ and let $s_1, s_2, \ldots, s_m$ be an enumeration of $Z$. Consider now the following \Wclang expression $\Gamma(e)$:
\[
  \begin{array}{l}
    \Gamma(e) := \mathsf{let} \ \mathsf{cs}_{s_1} = e_{s_1} \ \mathsf{in}\\
    \hspace{1.3cm} \mathsf{let} \ \mathsf{cs}_{s_2} = e_{s_2} \ \mathsf{in}\\
    \hspace{1.3cm} \dots\\
    \hspace{1.3cm} \mathsf{let} \ \mathsf{cs}_{s_m} = e_{s_m} \ \mathsf{in}\\
    \hspace{1.3cm} \Upsilon(e)\\
  \end{array}
\]
where, for all $s \in Z$,
\[
  \begin{array}{l}
e_{s} = \mathsf{let} \ \mathsf{fixOrder} = \bigl(\mathsf{cfor}\ X= 0 \times \bigl(\rowdom(v) \cdot \rowdom(v)^T \bigr), \ S=\mathsf{W}(\rowdom(v)^T), \ V=\rowdom(v) \ . \\
    \hspace{5.5cm} X+V \cdot S, \ \mathsf{W}(V^T-S), \ V-S^T\bigr)\\
    \hspace{2.5cm} \mathsf{in}\ (\rowdom(v)^T\cdot \mathsf{fixOrder})^T
  \end{array}
\]
where $v \in C$ with $\size(v) = s \times 1$ and the other matrix variables $S$, $V$, $X$ are of type such that $e_s$ is well typed.

We prove that $\sem{e}(\I)=\sem{\Gamma(e)}(\I)$ for all instances $\I$ over $\scm$.

Let $\I = (\sigma, \mat)$ be an instance over $\scm$. In $e_{s}$ defined above, the variable $\mathsf{fixOrder}$ stores $P^{-1}S_{\leq,s}P$ where $P$ is a permutation matrix and $S_{\leq,s}$ is the $\sigma(s) \times \sigma(s)$-matrix having the property that $(S_{\leq,s})_{j,k}$ equals $1$ if $j \leq k$ and $0$ otherwise.
(We remark that $S_{\leq,s}$ is also used in \cite{epla}, where it provides a crucial ingredient to show expressivity of various algorithms.) As a result, $\mathsf{cs}_{s}$ is a column vector that stores a permutation of $[ 1 \ 2 \ \dots \ \sigma(s) ]$. If the value 1 is at position $i_1$ in $\mathsf{cs}_{s}$, then $\Apply[g](\mathsf{cs}_{s})$ obtains the canonical vector $b_{i_1}$ which is stored in $v$. Next, $v$ contains $\Apply[g](\mathsf{cs}_{s} - \rowdom(v))$ which obtains the canonical vector $b_{i_2}$ where the value at position $i_2$ in $\mathsf{cs}_{s}$ is $2$, et cetera.

Since there exists a possible computation in which $\mathsf{fixOrder}$ contains exactly $S_{\leq,s}$ (that is, the permutation matrix $P$ above is the identity matrix $I_{\sigma(s) \times \sigma(s)}$), which leads $v$ to obtain all canonical vectors in order (so first $b_1$ ($i_1 = 1$), then $b_2$ ($i_2 = 2$), etc.), we have that $\sem{e}(\I) \subseteq \sem{\Gamma(e)}(\I)$.

We now show the converse inclusion, i.e., $\sem{\Gamma(e)}(\I) \subseteq \sem{e}(\I)$, which by the other inclusion is equivalent to the statement that $\sem{\Gamma(e)}(\I)$ is a singleton. The only potential reason why $\sem{\Gamma(e)}(\I)$ isn't a singleton is due to the nondeterministic output of the witness operator in the $e_{s}$ expressions defined above (note that, by construction, $\Upsilon(e)$ doesn't use the witness operator).

Let $A \in \sem{\Gamma(e)}(\I)$. Then $A$ is obtained, for each $s \in Z$, by some particular choice of $\sigma(s)+1$ witness functions $\pi_s = (w_1, \ldots, w_{\sigma(s)+1})$: one corresponding to the witness operator that initializes $S$ and $\sigma(s)$ witness functions to update $S$ within the loop.

For $s \in Z$, let $P_{\pi_s}$ be the permutation matrix where, for $j \in \{1,\ldots,\sigma(s)\}$, the $j$-th column of $P_{\pi_s}$ is the vector assigned to $S$ in the $j$-th iteration of the loop. Let, for size symbols $s$, $\rho_\pi(s)$ equal $P_{\pi_s}$ if $s \in Z$ and equal the identity matrix $I_{\sigma(s) \times \sigma(s)}$ otherwise.

Let $\I_\pi$ be the instance over $\scm$, where $\I_\pi(M) = \rho_\pi^{-1}(s)\I(M)\rho_\pi(s')$ for all matrix variables $M$ with $\size(M)=(s,s')$.

\sloppy Since $\Gamma(e)$ is a \Wclang expression, it follows that $\Gamma(e)$ expresses an order-independent query (by Lemma~\ref{order_independent}). Therefore, $\rho_\pi^{-1}(s) A \rho_\pi(s') \in \sem{\Gamma(e)}(\I_\pi)$ where $\ttype(\Gamma(e)) = (s, s')$. Note that $\rho_\pi^{-1}(s) A \rho_\pi(s')$ is then obtained by choosing, for each $s \in Z$, the $\sigma(s)+1$ witness functions $\pi_s' = (w'_{1}, \ldots, w'_{\sigma(s)+1})$ such that canonical vectors are obtained in order, so first $(1,0,\ldots,0)^T$, then $(0,1,0,\ldots,0)^T$, etc., followed by the zero vector of dimension $\sigma(s)$.

Since the canonical vectors are generated in the same order as produced by $e$, we have $\rho_\pi^{-1}(s) A \rho_\pi(s') \in \sem{e}(\I_\pi)$. Since by assumption, $e$ expresses an order-independent query, namely $Q$, we have that $A \in \sem{e}(\I)$. Consequently, $\sem{\Gamma(e)}(\I) \subseteq \sem{e}(\I)$ and so $\sem{\Gamma(e)}(\I) = \sem{e}(\I)$.
\end{proof}
\begin{corollary}
\Wclang is strictly more expressive than \clang (even) for deterministic graph queries.
\end{corollary}
\begin{proof}
Consider the deterministic graph query $Q$ that detects the existence of $4$-cliques. By Proposition~\ref{prop:clang_no_4clique}, $Q$ is not expressible in \clang. It is shown in \cite[Example~3.3]{epla} that $Q$ is expressible in \langfor and therefore in $\sifor$. Since $Q$ is order-independent, we have by Theorem~\ref{thm:char_wclang} that $Q$ is expressible in \Wclang.
\end{proof}
\section{Query Optimization}\label{sec:query_optimization}
It follows from Section~\ref{sec:witness} that $\Wclang$, due to its order-independent nature, is strictly less expressive than $\sifor$. This naturally raises the question whether this loss in expressivity can be leveraged for query optimization. Indeed, the nondeterministic witness operator defined in the context of first-order logic is conjectured to yield query optimization opportunities as compared to an operator that always picks a fixed nonzero entry (for example, the first nonzero entry) \cite[Section~7]{nd1}. However, we are unaware of such optimization strategies. In this section, we provide empirical evidence that a very basic query optimization strategy can leverage the nondeterministic freedom of \Wclang to compute graph queries based on edge traversals more efficiently. We assume in this section that all graphs are undirected.

Many graph algorithms traverse the edges of the graph, and Parallel Breadth-First Search (BFS) \cite{parallelBFS} can be used to traverse graphs in a highly parallel manner. The number of parallel steps using Parallel BFS to traverse a connected graph $G$ starting from a fixed vertex $v$ is equal to the maximum among the lengths of a shortest path between $v$ and another vertex, which is called the \emph{eccentricity} of $v$ in $G$ \cite{eccentricity}.\footnote{To be precise, we add one to eccentricity to obtain the number of parallel steps. Also, for arbitrary (possibly not connected) graphs, the number of parallel steps is the sum of the number of parallel steps of its connected components, assuming BFS starts from single vertices.} The choice of the starting vertex $v$ therefore influences the parallel running time. A typical implementation using an imperative programming language would take $v$ to be the ``first'' vertex, that is, the first in the linear order in which the data is stored (which is leakage from the storage layer to the conceptual layer).

If the graph represents a social network, then it is natural to conjecture that the vertices of highest degree (degree of a vertex $v$ being the number of vertices adjacent to $v$) typically have a lower eccentricity, that is, ``hubs'' are likely closer to the ``middle'' of the graph, compared to a random vertex. If this conjecture indeed holds and vertex degree information is available, then this leads to a very basic query optimization strategy: every time the witness operator is applied, the entry that is not set to zero corresponds to a vertex of highest degree (among all vertices of the graph). Of course, choosing a vertex of highest degree can be implemented directly in \langfor. The point, however, is to let the DBMS optimize the query instead of the programmer.

To test the conjecture, we compute the ratio between (1) the average number of parallel execution steps among the highest degree vertices and (2) the average number of parallel execution steps of a random sample of 100 vertices, for 100 synthetic social network graphs having $n$ vertices, for $n = a \cdot 10^k \geq 500$ with $a \in \{2, 5, 10\}$ and $k \in \{2,3,4\}$, that were generated using a tool from the literature called ABCDe \cite{abcdegenerator} specifically designed to generate synthetic social network graphs.

\begin{figure}
    \centering
    \includegraphics[width=0.7\linewidth]{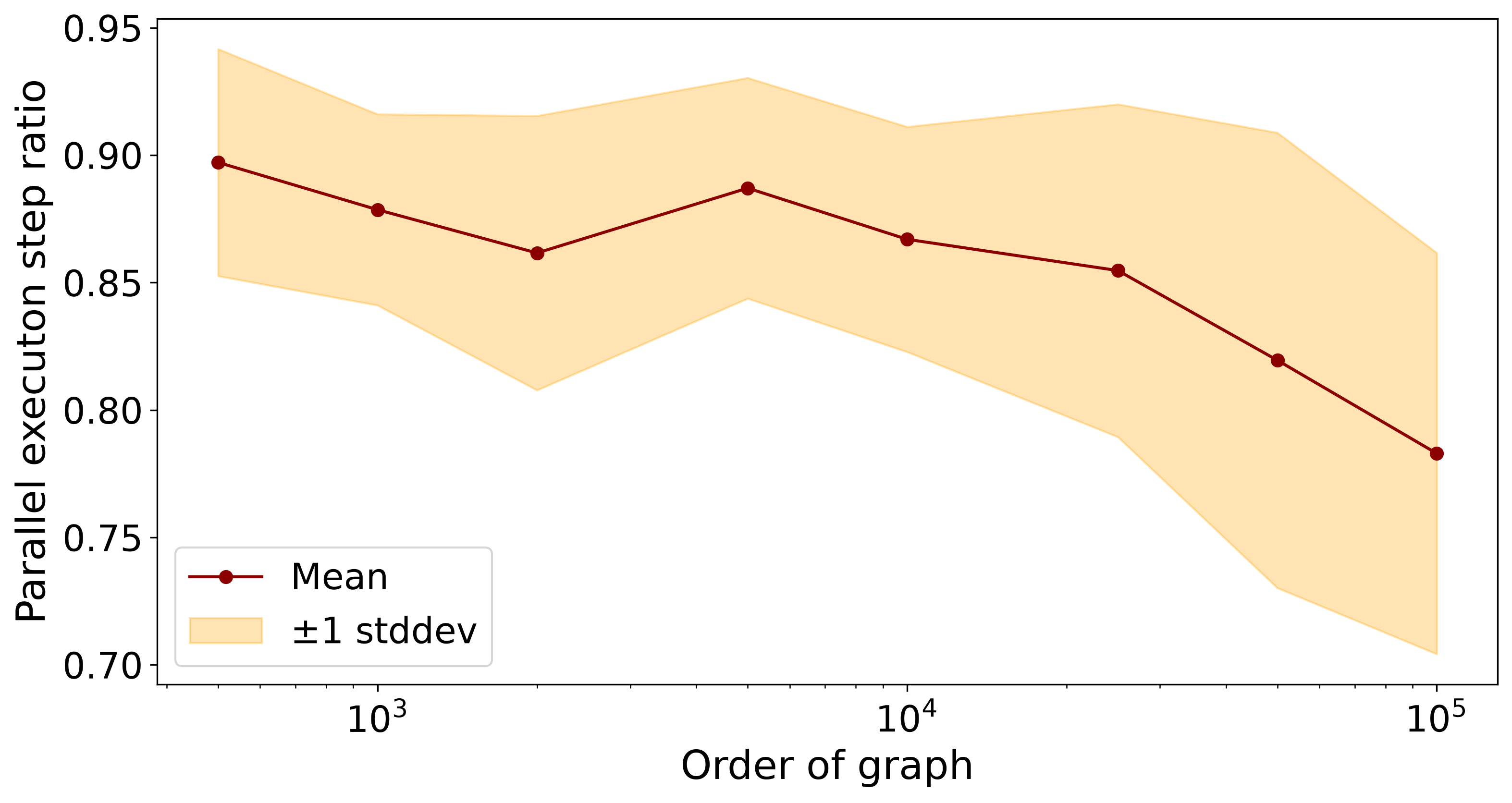}
    \caption{Ratio between number of parallel execution steps by choosing a highest degree vertex compared to a random vertex. Values lower than one therefore correspond to (expected) parallel runtime improvement when choosing a highest degree vertex.}
    \label{stepratioplot}
\end{figure}

The mean and standard deviation of the 100 obtained ratios for each of these 8 values of $n$ are depicted in Figure~\ref{stepratioplot}. While the graphs considered are not very large (otherwise the computational burden of generating and computing the eccentricity values for many graphs is too big), Figure~\ref{stepratioplot} suggests that, in particular when the graphs get large, this basic query optimization strategy leads to significantly less parallel execution steps.

Finally, we consider an example of an expression where this basic query optimization strategy could be used.
\begin{example}
    [Number of connected components] \label{q1} Consider the following \Wclang expression $e$ 
\[
\begin{array}{l}
     \mathsf{cfor}\ c= 0 \times 1_M,V=\rowdom(M), r = f_1 \ . \ c+\Apply[g](r^T \cdot r), V-r, f_2
\end{array}
\]
where
\begin{align*}
    f_1 &:= \quad \mathsf{cfor} \ t=(\mathsf{W}(\rowdom(M)^T))^T \ . \ f_3\\
    f_2 &:= \quad \mathsf{cfor} \ t=(\mathsf{W}((V-r)^T))^T \ . \ f_3\\
    f_3 &:= \quad \Apply[g](t+M \cdot t)
\end{align*}
and $g(x)$ equals $1$ if $x\neq0$ and $x$ otherwise.

If $\I$ is an instance mapping $M$ to the adjacency matrix of a graph $G$, then $\sem{e}(\I)$ evaluates to the $1 \times 1$-matrix that contains as its sole value the number of connected components of $G$.
In the above expression $e$, a random vertex $t$ is chosen by $\mathsf{W}$. During each iteration, the neighbors of the vertices of $t$ are found until no more progress is made (assuming the efficient implementation of \cite{graphAlgEng} where the looping construct exits the loop once no progress is made during an iteration). Therefore, the number of iterations per connected components coincides with the eccentricity (plus one) of the vertex chosen by the witness function in $f_1$ and $f_2$ --- hence the outlined basic query optimization strategy would likely result in fewer iterations when $G$ is a social network.
\end{example}

While these empirical results provide evidence that this strategy has a positive effect on the parallel runtime on social network instances, it is of course not hard to come up with adversarial input where the parallel runtime is provably worse compared to random (e.g.,\ glue a star graph with at least 4 vertices to a long line graph).

\section{Discussion}
\begin{figure}
    \centering
    \begin{tikzpicture}
     [ outerbox/.style={draw, rounded corners, thick, minimum width=8.5cm, minimum height=5.8cm}]
     \node[outerbox] (A) at (0.2,0) {};
     \node[font = \Large] at (-2,2.6) {deterministic queries};

    \draw (0.3,0) circle (0.35cm);
    \node[font = \Large] at (0.3,0) {$\mathsf{ML}$};
    
    \draw (0.3,-0.6) ellipse (1.5cm and 1.2cm);
    \node[font=\Large] at (0.3,-0.6) {$\sf cfor\text{-}\mathsf{ML}$};
    \fill (0.2,-1.1) circle (2pt); 
    \node[font = \small, right] at (0.3,-1.1) {TC};
    \fill (0.2,-1.5) circle (2pt); 
    \node[font = \small, right] at (0.3,-1.5) {Inv};

    \node[font = \Large] at (0.2,1.4) {$\sf Wcfor\text{-}\mathsf{ML}$};
    \fill (0.3,0.8) circle (2pt); 
    \node[font = \small,right] at (0.4,0.8) {4-clique};
    
    \draw (-0.5,0) ellipse (2.9cm and 2.3cm);
    \node[font = \Large, rotate=30] at (-1.8,1.6) {$\sf sifor\text{-}\mathsf{ML}$};
    \fill (-2.9,-0.2) circle (2pt);
    \node[font = \small,right] at (-2.8,-0.2) {LU};
    \fill (-2.9,-0.6) circle (2pt); 
    \node[font = \small,right] at (-2.8,-0.6) {first};
    \node[font = \small,right] at (-2.8,-0.95) {vertex};
     
    \draw (1.1,0) ellipse (2.95cm and 2.35cm);
    \node[rotate=-35,font = \Large] at (2.7,1.5) {order-};
    \node[rotate=-35,font = \Large] at (2.7,1) {independent};
\end{tikzpicture}
    \caption{Expressivity results for deterministic queries. Here TC denotes transitive closure, Inv denotes matrix inversion, LU denotes LU decomposition, and first vertex denotes the query that obtains the first vertex in the adjacency matrix representing the graph.}
    \label{fig:expressivity}
\end{figure}
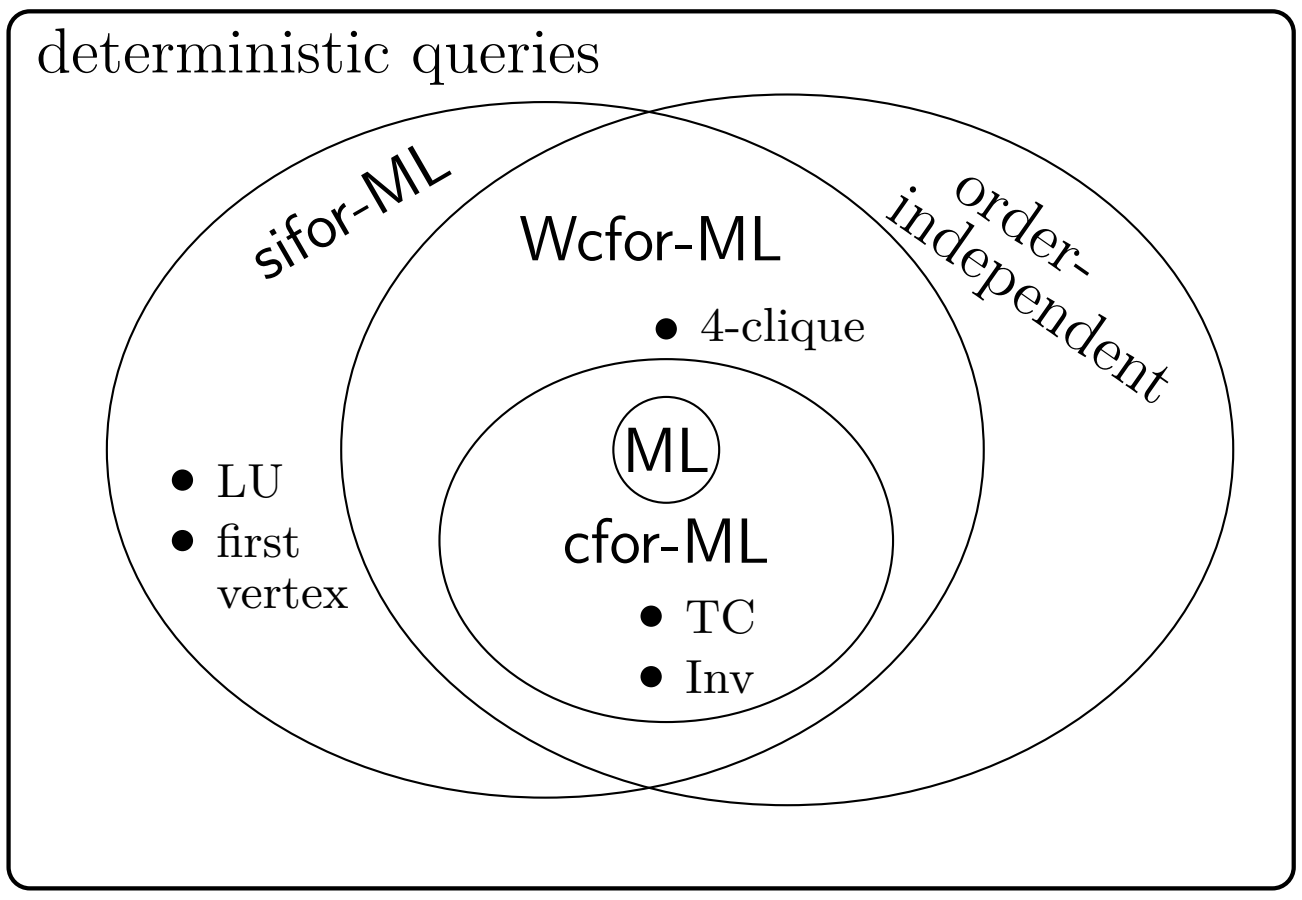

It is well known that graph algorithms can be naturally defined in terms of linear algebra through the adjacency matrix representation \cite{Kepner2016GraphBLAS,KepnerGilbert2011}. Since graph algorithms should not depend on the order of the vertices used to construct the adjacency matrix, it is natural to consider query languages for matrices that are order-independent. It turns out that one can trade the order-dependence of the language of \sifor (which is \langfor from the literature with simultaneous induction, i.e., multiple variables in the loop) for nondeterminism in another language, namely \Wclang, that we define in this paper. That is, \Wclang restricted to deterministic queries is equivalent to \sifor restricted to order-independent queries. The nondeterminism of \Wclang is due to the witness operator, which has been carried over from the eponymous operator in first-order logic. Removing the witness operator from \Wclang, we obtain \clang, which is the base formal matrix language \lang with Chandra-like looping. While \clang is less expressive than \Wclang (it cannot detect four-cliques), it is able to express matrix inversion and determinant. Figure~\ref{fig:expressivity} summarizes the expressivity results of this paper. 

As future directions for research, it would be interesting to link the  hierarchy of Figure~\ref{fig:expressivity} with hierarchies for other data models and their formal query languages. Indeed, \lang has been shown to form a subclass of the relational algebra with aggregates (in fact, with summation) defined by Libkin \cite{libkin/SQL/TCS}, see \cite[Theorem~8]{matlang}, and a subclass of \lang has been linked to free-connex and q-hierarchical fragments of conjunctive first-order logic \cite{MunozRiverosVansummeren/LMCS/enum}. Also \lang is shown equivalent to a $3$-variable subclass of first-order logic with semiring semantics \cite{brijderkrelation}. Moreover, \langfor has been linked to a class of uniform arithmetic circuits \cite{epla} and there is a close connection between \lang and graph neural networks (GNNs) \cite{geerts/GNN/MATLANG/2022}. It would be interesting to see whether equivalences of \Wclang with classes in those hierarchies can be obtained. Also, it would be interesting to see whether a declarative counterpart to \lang can be formulated, akin to the declarative language MPLang \cite{GNN/MPLang/2026} that captures the computation of GNNs.

A natural way to add support for user-defined graph algorithms in graph databases is by extending the query language, which can take the form of a single language, like LaraDB \cite{hutchison} which combines relational and linear algebraic constructs, or separate languages with calls to go from one to another, like done in \cite{graphAlgEng}. It would also be interesting to compare with these languages and other programming languages for databases, like the recent Rel programming language \cite{RelPL}.

Simultaneous induction is known to not add expressivity in the context of first-order logic, \cite[Theorem~8.2.2]{simind}, the proof relying on  increasing the number of attributes through joins. This, however, is not possible in the setting of matrices: increasing the number of attributes corresponds to another data model, the more general data model of multidimensional matrices, that is, tensors. This naturally leads to the open question whether the increase in working memory when moving from \langfor to \sifor increases expressivity. Moreover, it is natural to consider generalizing the results of this paper, including generalizing notions like the witness operator, to the setting of tensors.

Regarding the basic query optimization strategy outlined in Section~\ref{sec:query_optimization}, it would be interesting to consider other natural workloads, including workloads where the matrices are not adjacency matrices. In general, every equality in linear algebra corresponds to a rewriting rule that can potentially be used for query optimization, but this has been largely unexplored. Associativity of matrix multiplication leads to the well-known Matrix Chain Multiplication problem (FAQ \cite{FAQpaper} being a generalization of this problem), but it would be interesting to explore query optimization strategies utilizing more linear algebra.

\bibliography{matlang}

\newpage

\appendix

\section{Appendix} 

\subsection{Proof of Lemma~\ref{equivalence_lemma}}

We prove the statement by structural induction on $e$.

If the top-level construct defining $e$ is not the looping construct, then $e$ is a \lang-expression by the induction hypothesis. Indeed, let $e$ be for example of the form $(e_1)^T$ where $e_1$ is a \clang expression. By induction hypothesis, there exists a \lang-expression $e_1'$ such that $\sem{e_1}(\I) = \sem{e_1'}(\I)$ for all instances $\I = (\sigma, \mat)$ over $\scm$. Consider the \lang-expression $e' := (e_1')^T$. Then, $\sem{e}(\I) = \sem{e_1^T}(\I) = \sem{(e_1')^T}(\I) = \sem{e'}(\I)$. The remaining forms of $e$ are handled in a similar manner.

Assume now that $e$ is of the form:
\[
\mathsf{cfor} \ Y_1=f_1, \ldots, Y_n=f_n\ .\ e_1, \ldots, e_n
\]
Recall that $e_i$ may depend on the matrix variables $Y_1,\dots,Y_n$, let us denote this dependency as $e_i(Y_1,\dots,Y_n)$.

By induction hypothesis, there exists $f_1',\dots,f_n'$ and $e_1', \dots, e_n'$ such that:
$\sem{f_i}(\I) = \sem{f_i'}(\I)$ and  $\sem{e_i}(\I) = \sem{e_i'}(\I)$ for all $ \ i \in \{1,\dots,n\}$.

Consider the \lang-expression,
\begin{align*}
e' &:=  \ \mathsf{let} \ Y_1=f_1' \ \mathsf{in}\\
& \hspace{0.8cm} \mathsf{let} \ Y_2=f_2' \ \mathsf{in} \\
& \hspace{0.8cm} \vdots \\
& \hspace{0.8cm} \mathsf{let} \ Y_n=f_n' \ \mathsf{in} \\
& \hspace{0.8cm} \mathsf{let} \ Y_{1,1}=e_1'(Y_1,\dots,Y_n) \ \mathsf{in} \\
& \hspace{0.8cm}\mathsf{let} \ Y_{2,1}=e_2'(Y_1,\dots,Y_n) \ \mathsf{in} \\
& \hspace{0.8cm} \vdots \\
& \hspace{0.8cm} \mathsf{let} \ Y_{n,1}=e_n'(Y_1,\dots,Y_n) \ \mathsf{in} \\
& \hspace{0.8cm} \mathsf{let} \ Y_{1,2}=e_1'(Y_{1,1},\dots,Y_{n,1}) \ \mathsf{in} \\
& \hspace{0.8cm} \vdots \\
& \hspace{0.8cm} \mathsf{let} \ Y_{n,2}=e_n'(Y_{1,1},\dots,Y_{n,1}) \ \mathsf{in} \\
& \hspace{0.8cm} \vdots \\
& \hspace{0.8cm} \mathsf{let} \ Y_{1,m-1}=e_1'(Y_{1,m-2},\dots,Y_{n,m-2})  \ \mathsf{in} \\
& \hspace{0.8cm} \vdots \\
& \hspace{0.8cm} \mathsf{let} \ Y_{n,m-1}=e_n'(Y_{1,m-2},\dots,Y_{n,m-2})  \ \mathsf{in} \\
& \hspace{0.8cm} e_1'(Y_{1,m-1},\dots,Y_{n,m-1})
\end{align*}
where $\size(Y_n)=(s_1,s_2)$ and $m=\sigma(s_1)$.

It is straightforward to verify that $\sem{e}(\I) = \sem{e'}(\I)$ for all instances $\I = (\sigma, \mat)$ over $\scm$ (note the fixed $\sigma$), as required.

\subsection{Proof of Lemma~\ref{order_independent}}

\noindent Recall that a \textit{permutation} of a set $S$ is a one-to-one correspondence $\pi: S \to S$ and that the \emph{permutation matrix} of a permutation $\pi$ of $\{1,2,\ldots,n\}$ is the $n \times n$-matrix $P_{\pi}$ such that $(P_{\pi})_{i,j}$ equals $1$ if $j = \pi(i)$ and equals $0$ otherwise. For notational convenience, for some permutation $\pi$, $P$ is a permutation matrix such that $P = P_{\pi}$.

We now recall some well-known properties of permutation matrices from \cite{laresult} below.
\begin{lemma}(\cite[Proposition~3.122(b)]{laresult})
\label{lem_invariant}
    Let $P$ be a permutation matrix, then
    \begin{itemize}
        \item $(P)^{-1}=(P)^T$
        \item $P_{\pi^{-1}}=(P_{\pi})^{-1} = (P_{\pi})^T$
    \end{itemize}
\end{lemma}

\begin{lemma}(\cite[Proposition~3.123]{laresult})
\label{lem_permutations}
     Let $m,n \in \mathbb{N}$, $\pi_1$,$\pi_2$ be permutations of $\{1,\ldots,m\}$ and $\{1,\ldots,n\}$ respectively. Let $P_{1}, P_{2}$ be permutation matrices. Let $A$ be an $m \times n$ matrix. Then for all $i \in \{1,\ldots,m\} \textit{ and } j \in \{1,\ldots,n\}$, $(P_{1}A)_{i,j} = A_{\pi_1(i),j}$ and 
    $(AP_{2})_{i,j} = A_{i,\pi_2^{-1}(j)}$.
\end{lemma}
Recall that the $\textit{Hadamard product}$ \cite{hadamardresult} of $m \times n$ matrices $A$ and $B$ is given by:\\ $(A \odot B)_{i,j} = A_{i,j}B_{i,j}, \text{where }i \in \{1,\dots,m \}, j \in \{1,\dots,n\}$.

\begin{lemma}
\label{lem_hadamardperm}
    Let $A,B$ be $m \times n$ matrices. Let $P_1,P_2$ be permutation matrices of dimensions $m,n$ respectively. Then, $(P_1A) \odot (P_1B) = P_1(A \odot B)$ and $(AP_2) \odot (BP_2) = (A \odot B)P_2$.
\end{lemma}
\sloppy
\begin{proof}
     We know $\bigl((P_1A) \odot (P_1B)\bigr )_{i,j} = (P_1A)_{i,j} (P_1B)_{i,j}$. Then by Lemma~\ref{lem_permutations}, $(P_1A)_{i,j} (P_1B)_{i,j} = A_{\pi_1(i),j}B_{\pi_1(i),j}$. Clearly $  A_{\pi_1(i),j}B_{\pi_1(i),j} = (A \odot B)_{\pi_1(i),j}= (P_1(A \odot B))_{i,j}$, which proves the first equality. By symmetry, the second equality holds.
\end{proof}

\begin{lemma}
\label{lem_Eij_pinvariant}
    Let $E(i,j)$ be an $m \times n$ matrix such that $E(i,j)_{p,q}$ is $1$ if $p=i$ and $q=j$, $0$ otherwise and $P_1,P_2$ be permutation matrices with respect to $\pi_1,\pi_2$ respectively. Then,
    \begin{itemize}
        \item[(i)] $P_1^{-1}E(i,j) = E(\pi_1(i),j)$
        \item[(ii)] $E(i,j)P_2 =E(i,\pi_2(j))$
    \end{itemize}
\end{lemma}
\begin{proof} \hfill
\begin{itemize}
    \item[(i)] We have $(P_1^{-1}E(i,j))_{p,q} = (E(i,j))_{\pi_1^{-1}(p),q}$, by Lemma~\ref{lem_permutations}.\\
    By definition,
    $ (E(i,j))_{\pi_1^{-1}(p),q} = \begin{cases}
1, \text{if } \pi_1^{-1}(p) = i \text{ and } q=j\\
0, \text{ otherwise}
    \end{cases}
    $.\\
    We know that $ \pi_1^{-1}(p) = i$ implies that $\pi_1(i) = p$, as a result, we have,\\
    $ (E(i,j))_{\pi_1^{-1}(p),q} = \begin{cases}
1, \text{if } \pi_1(i) = p \text{ and } q=j\\
0, \text{ otherwise}
    \end{cases}
    $.\\
    Clearly, $ (E(\pi_1(i),j))_{p,q} = \begin{cases}
1, \text{if } \pi_1(i) = p \text{ and } j=q\\
0, \text{ otherwise}
    \end{cases}
    $\\
    Therefore, $(P_1^{-1}E(i,j))_{p,q}=(E(\pi_1(i),j))_{p,q}$.
    \item[(ii)]  Similarly, $(E(i,j)P_2)_{p,q} = (E(i,j))_{p,\pi_2(q)}$, by Lemma~\ref{lem_permutations}\\
    By definition, $(E(i,j))_{p,\pi_2(q)} = \begin{cases}
1, \text{if }  p=i \text{ and } \pi_2(q)=j\\
0, \text{ otherwise}
    \end{cases}
    $.\\
    Then $(E(i,j))_{p,\pi_2(q)} = \begin{cases}
1, \text{if }  p=i \text{ and } q=\pi_2^{-1}(j)\\
0, \text{ otherwise}
    \end{cases}
    $.\\
    Clearly, $(E(i,\pi_2^{-1}(j)))_{p,q} = \begin{cases}
1, \text{if }  p=i \text{ and } q=\pi_2^{-1}(j)\\
0, \text{ otherwise}
    \end{cases}
    $, as a result,\\ 
    $(E(i,j)P_2)_{p,q}=(E(i,\pi_2^{-1}(j)))_{p,q}$.
\end{itemize}
\end{proof}
Note that for a size term $s_i$, $P_i$ is a permutation matrix of dimension $\sigma(s_i)$, such that if $s_i=s_j$ then $P_i=P_j$.
\begin{lemma}
    \label{lemma_pinvariant_instances}
    Let $\scm = (\Mnam,\size)$ be a schema. For all instances $\I = (\sigma, \mat)$ over $\scm$, $\I'[Y:=P_3^{-1}AP_4](M) = P_1^{-1}\I[Y:=A](M)P_2$, where for all $M \in \Mnam$, $\I'$ is the instance over $\scm$ such that $\I'(M) = P_{1}^{-1} \I(M) P_{2}$ with $\size(M) = (s_1,s_2)$ for all $M \in \Mnam$, $\size(Y) = (s_3,s_4)$ and $A$ is a $\sigma(s_3) \times \sigma(s_4)$ matrix.
\end{lemma}
\begin{proof}
    Let $M \in \Mnam$, then we have $\I'(M) = P_{1}^{-1} \I(M) P_{2}$ where $\size(M) = (s_1,s_2)$.\\
    Consider the following cases;\\
    \textbf{Case 1.} $M \neq Y$.\\
    Here, $\I'[Y:=P_3^{-1}AP_4](M) = \I'(M)$. Since $ \I'(M) = P_1^{-1}(\I(M))P_2$ and $ P_1^{-1}(\I(M))P_2 = P_1^{-1}(\I[Y:=A](M))P_2$. We have the result.\\
    \textbf{Case 2.} $M=Y$.\\
    Here, $\I'[Y:=P_3^{-1}AP_4](M) = P_3^{-1}AP_4$. Then $P_3^{-1}AP_4 = P_1^{-1}AP_2$, since $\size(M)=\size(Y)$. Now, $P_1^{-1}AP_2 = P_1^{-1}(\I[Y:=A](M))P_2$, hence the proof.
\end{proof}
For an $m \times n$ matrix $A$, the set $\mathsf{W}(A)$ can also be defined as  $\mathsf{\mathsf{W}}(A) = \{\sum_{i=1}^{m} (E(i,f(i)) \odot A) \mid f\text{ is a witness function of } A\}$ where $E(i,f(i))$ is the $m \times n$ matrix having $1$ at position $(p,q)$ if $p=i$ and $q=f(i)$, $0$ everywhere else.

Recall that the semantics of $\mathsf{cfor}$ in \Wclang is as follows. Let $A_{Y_i,0} \in S_{Y_i,0} := \llbracket f_i \rrbracket(\I)$ for $i \in \{1,2,\dots,n\}$ and, for $k \in \{1,\ldots,m\}$ where $m$ is the number of rows of $S_{Y_n,0}$, 
$S_{Y_i,k} := \bigcup_{\substack{(A_{Y_1,k-1},A_{Y_2,k-1},\dots,A_{Y_n,k-1}) \\ \in (S_{Y_1,k-1}\times S_{Y_2,k-1} \times \dots \times S_{Y_n,k-1})}}\sem{e_i}(\I [Y_j := A_{Y_j,k-1} \text{ for all } j \in \{1,\ldots,n\} ])$.
Then 
$\sem{ \mathsf{cfor}\ Y_1=f_1, \ldots, Y_n=f_n\ .\ e_1, \ldots, e_n}(\I) := S_{Y_1,m}$.

\begin{proof}[Proof of Lemma~\ref{order_independent}]
Let $\scm = (\Mnam,\size)$ be a schema and let $\I = (\sigma, \mat)$ be an instance over $\scm$.  For a size term $s_i$, let $\pi_i$ be the permutation of $\{1,2,\ldots,\sigma(s_i)\}$ such that, $P_i = P_{\pi_i}$.

We know that a query $Q$ is expressible in \Wclang if there exists a \Wclang-expression $e$ such that $Q(\I)=\sem{e}(\I)$ for all instances $\I$ over $\scm$. It is enough to prove that for any \Wclang expression $e$ well-typed with respect to $\scm$, $\sem{e}(\I') = \{P_{1}^{-1} A P_{2} \mid A \in \sem{e}(\I)\}$ where $\scm \vdash e: {s_1} \times {s_2}$ and $\I'$ is the instance over $\scm$ such that $\I'(M) = P_{3}^{-1} \I(M) P_4$ where $\size(M) = (s_3,s_4)$ for all $M \in \Mnam$.

We prove this equality by structural induction on $e$.

\noindent\textbf{Case 1.} Assume that $e = M$, where $M \in \Mnam$. By the operational semantics, since $M \in \Mnam$, we have $\sem{M}(\I) = \{\I(M)\}$, then $ \sem{e}(\I)= \sem{M}(\I) = \{\I(M)\}$, which implies that $s_1=s_3$ and $s_2=s_4$. \\Consider,
\begin{align*}
    \sem{e}(\I') &= \sem{M}(\I') \\
      &= \{\I'(M)\}\\
      &= \{P_{1}^{-1}\I(M)P_{2}\}\\
      &= \{P_{1}^{-1}AP_{2} \mid A \in \{\I(M)\}\}\\
      &= \{P_{1}^{-1}AP_{2} \mid A \in \sem{e}(\I)\}
\end{align*}
which proves this case.

\noindent\textbf{Case 2.} Assume that $e=(e')^T$. By the induction hypothesis, $\sem{e'}(\I') = \{P_{2}^{-1}BP_{1} \mid B \in \sem{e'}(\I)\}$. Note that $\scm\vdash e':{s_2} \times {s_1} $.\\
Consider, \begin{align*}
    \sem{e}(\I') &= \sem{(e')^T}(\I')\\
    &= \{C^T\mid C\in \sem{e'}(\I')\}\\
    &= \{(P_2^{-1}BP_1)^T \mid B \in \sem{e'}(\I)\}\\
    &= \{(P_1)^T(B)^T(P_2^{-1})^T \mid B \in \sem{e'}(\I)\}\\
    &= \{P_1^{-1}B^TP_2 \mid B \in \sem{e'}(\I)\} \text{ (by Lemma~\ref{lem_invariant})}\\
   &= \{P_1^{-1}AP_2 \mid A = B^T, B \in \sem{e'}(\I)\} \\
    &= \{P_1^{-1}AP_2 \mid A \in \{B^T \mid B \in \sem{e'}(\I)\}\} \\
    &= \{P_1^{-1}AP_2 \mid A \in \sem{(e')^T}(\I)\}\\
    &= \{P_1^{-1}AP_2 \mid A \in \sem{e}(\I)\}
\end{align*}
Hence proved for this case.

\noindent\textbf{Case 3.} Assume that $e = \rowdom(e')$. By the induction hypothesis $\sem{e'}(\I') = \{P_{1}^{-1}BP_{3} \mid B \in \sem{e'}(\I)\}$, where $\scm\vdash e':{s_1} \times {s_3} $ for size terms $s_1$ and $s_3$. We need to prove that $\sem{e}(\I')=\{P_{1}^{-1}AP_{2} \mid A \in \sem{e}(\I)\}$ where $\sigma(s_2) = 1$.\\
Consider, \begin{align*}
    \sem{e}(\I') &= \sem{\rowdom(e')}(\I')\\
    &= \{\rowdom(C) \mid C \in \sem{e'}(\I')\}\\
    &= \{\rowdom(P_1^{-1}BP_3) \mid B \in \sem{e'}(\I)\}\\
     &= \{\rowdom(B) \mid B \in \sem{e'}(\I)\}\\
    &= \{P_1^{-1}(\rowdom(B))P_2 \mid B \in \sem{e'}(\I)\}\\
    &= \{P_1^{-1}AP_2 \mid A=\rowdom(B), B \in \sem{e'}(\I)\}\\
    &= \{P_1^{-1}AP_2 \mid A \in \{\rowdom(B) \mid B \in \sem{e'}(\I)\}\}\\
    &= \{P_1^{-1}AP_2 \mid A \in \sem{\rowdom(e')}(\I)\}\\
    &= \{P_1^{-1}AP_2 \mid A \in \sem{e}(\I)\}
\end{align*}
Hence this case is proved.

\noindent\textbf{Case 4.} Assume that $e = \diag(e')$. By the induction hypothesis, $\sem{e'}(\I') = \{P_{1}^{-1}BP_{3} \mid B \in \sem{e'}(\I)\}$,where $\sigma(s_3)=1$, $\scm\vdash e':{s_1} \times s_3 $. 
We need to prove that $\sem{e}(\I') = \{P_{1}^{-1}AP_{2} \mid A \in \sem{e}(\I)\}$, where $\sigma(s_1) = \sigma(s_2)$.\\
Consider, \begin{align*}
    \sem{e}(\I') &= \sem{\diag(e')}(\I')\\
    &= \{\diag(C) \mid C \in \sem{e'}(\I')\}\\
    &= \{\diag(P_{1}^{-1}BP_{3}) \mid B \in \sem{e'}(\I)\}\\
    &= \{P_{1}^{-1}\diag(B)P_{2} \mid B \in \sem{e'}(\I)\}\\
    &= \{P_{1}^{-1}AP_{2} \mid A = \diag(B), B \in \sem{e'}(\I)\}\\
    &= \{P_{1}^{-1}AP_{2} \mid A \in \{\diag(B) \mid B \in \sem{e'}(\I)\}\}\\
    &= \{P_{1}^{-1}AP_{2} \mid A \in \sem{\diag(e')}(\I)\}\\
    &= \{P_{1}^{-1}AP_{2} \mid A \in \sem{e}(\I)\}
\end{align*}
Hence this case is proved.

\noindent\textbf{Case 5.} Assume that $e = e_1 \cdot e_2$. By induction hypothesis, $\sem{e_1}(\I') = \{P_{1}^{-1}B_1P_{3} \mid B_1 \in \sem{e_1}(\I)\}$ and $\sem{e_2}(\I') = \{P_{3}^{-1}B_2P_{2} \mid B_2 \in \sem{e_2}(\I)\}$, where $\scm \vdash e_1: {s_1} \times s_3, \scm \vdash e_2: s_3 \times {s_2}$.\\
Consider, \begin{align*}
    \sem{e}(\I') &= \sem{e_1 \cdot e_2 }(\I')\\
    &= \{C_1C_2 \mid C_1 \in \sem{e_1}(\I'), C_2 \in \sem{e_2}(\I')\}\\
    &= \{P_1^{-1}B_1P_3P_3^{-1}B_2P_2 \mid B_1 \in \sem{e_1}(\I), B_2 \in \sem{e_2}(\I)\}\\
    &= \{P_1^{-1}B_1B_2P_2 \mid B_1 \in \sem{e_1}(\I), B_2 \in \sem{e_2}(\I)\}\\
    &= \{P_1^{-1}AP_2 \mid A=B_1B_2, B_1 \in \sem{e_1}(\I), B_2 \in \sem{e_2}(\I)\}\\
    &= \{P_1^{-1}AP_2 \mid A \in \{B_1B_2 \mid B_1 \in \sem{e_1}(\I), B_2 \in \sem{e_2}(\I)\}\}\\
    &= \{P_1^{-1}AP_2 \mid A \in \sem{e_1 \cdot e_2}(\I)\}\\
    &= \{P_1^{-1}AP_2 \mid A \in \sem{e}(\I)\}
    \end{align*}
 Hence this case is proved.

\noindent\textbf{Case 6.} Assume that $e = \Apply[f](e_1,e_2,\ldots,e_n)$. By induction hypothesis, $\sem{e_k}(\I') = \{P_{1}^{-1}B_kP_{2} \mid B_k \in \sem{e_k}(\I)\}$, where $\scm \vdash e_k: {s_1} \times {s_2}$, for $k=1,2,\ldots,n$.\\
Consider, \begin{align*}
    \sem{e}(\I') &= \sem{\Apply[f](e_1,\ldots,e_n)}(\I')\\
    &= \{\Apply[f](C_1,\dots,C_n) \mid C_k \in \sem{e_k}(\I'), k\in \{1,\dots,n\}\}\\
    &= \{\Apply[f](P_1^{-1}B_1P_2,\dots,P_1^{-1}B_nP_2) \mid B_k \in \sem{e_k}(\I), k\in \{1,\dots,n\}\}\\
    \end{align*}
By Lemma~\ref{lem_permutations}, for $i \in \{1,2,\ldots,\sigma(s_1)\}$, $j \in \{1,2,\ldots,\sigma(s_2)\}$
\begin{align*}
(P^{-1}_{1}B_kP_{2})_{i,j} &= (P^{-1}_{1}B_k)_{i,\pi_2^{-1}(j)}\\
&= (B_k)_{\pi_1^{-1}(i),\pi_2^{-1}(j)}
    \end{align*}
For $B_k \in \sem{e_k}(\I)$,
\begin{align*}
\biggl (\Apply[f](P_1^{-1}B_1P_2,\dots,P_1^{-1}B_nP_2) \biggr )_{i,j} &= f\bigl ((B_1)_{\pi_1^{-1}(i),\pi_2^{-1}(j)},\ldots,(B_n)_{\pi_1^{-1}(i),\pi_2^{-1}(j)} \bigl )\\
&= \bigl (\Apply[f](B_1,\ldots,B_n)\bigr )_{\pi_1^{-1}(i),\pi_2^{-1}(j)}\\
&= \bigl ((\Apply[f](B_1,\ldots,B_n))P_{2}\bigr )_{\pi_1^{-1}(i),j} \\
&= \bigl (P_{1}^{-1}(\Apply[f](B_1,\ldots,B_n))P_{2} \bigr )_{i,j}
\end{align*}
Then,
\begin{align*}
\sem{e}(\I') &= \{P_{1}^{-1}\bigl (\Apply[f](B_1,\dots,B_n)\bigr )P_{2} \mid B_k \in \sem{e_k}(\I)\} \\
&= \{P_{1}^{-1} AP_{2} \mid A=\bigl(\Apply[f](B_1,\dots,B_n)\bigr ),B_k \in \sem{e_k}(\I)\} \\
     &= \{P_{1}^{-1}AP_{2} \mid A \in \{\Apply[f](B_1,\dots,B_n) \mid B_k \in \sem{e_k}(\I), k \in \{ 1,\dots,n\}\}\}\\
    &= \{P_{1}^{-1}AP_{2} \mid A \in \sem{\Apply[f](e_1,\dots,e_n)}(\I)\}\\
    &= \{P_{1}^{-1}AP_{2} \mid A \in \sem{e}(\I)\}
 \end{align*}
Hence, this case is proved.

\noindent\textbf{Case 7.} Assume that $e = \mathsf{W}(e')$. By induction hypothesis, $\sem{e'}(\I')=\{P_{1}^{-1}BP_{2} \mid B \in \sem{e'}(\I) \}$, where $\scm \vdash e':s_1\times s_2$ where $s_1$ and $s_2$ are size terms.\\
By definition,
\begin{align*}
    \sem{e}(\I')&=\sem{\mathsf{W}(e')}(\I')\\
    &= \bigcup_{C \in \sem{e'}(\I')}\mathsf{W}(C)\\
    &= \bigcup_{B \in \sem{e'}(\I)}\mathsf{W}(P_{1}^{-1}BP_{2})\\
    &= \bigcup_{B \in \sem{e'}(\I)}\Bigl\{ \sum_{i}\Bigl (E(i,f(i))\odot (P_{1}^{-1}BP_{2})\Bigr )\mid f \text{ is a witness function of } P_{1}^{-1}BP_{2} \Bigr \}
\end{align*}
Let $B \in \sem{e'}(\I)$ then for some witness function $f$ of $P_{1}^{-1}BP_{2}$, then
{\sloppy
\begin{align*}
    \sum_{i}\Bigl (E(i,f(i))\odot (P_{1}^{-1}BP_{2})\Bigr ) &=
            \sum_{i} \Bigl( \bigl( P_1^{-1}P_1E(i,f(i)) \bigr ) \odot (P_{1}^{-1} B P_{2})\Bigr) \\
            &= \sum_{i} \Bigl(\bigl (P_1^{-1}E(\pi_1^{-1}(i),f(i)) \bigr ) \odot (P_{1}^{-1} B P_{2})\Bigr) \text{ (Lemma~\ref{lem_Eij_pinvariant})} \\
            &=  \sum_{i} P_1^{-1}\Bigl( E(\pi_1^{-1}(i),f(i)) \odot ( B P_{2})\Bigr) \text{ (Lemma~\ref{lem_hadamardperm})}\\
            &= P_1^{-1} \sum_{i} \Bigl( E(i,f(\pi_1(i)))  \odot ( B P_{2})\Bigr) \ (\text{when }i:=\pi_1^{-1}(i))
\end{align*}}

By Lemma~\ref{lem_permutations}, $f$ is a witness function of $P_1^{-1}BP_2$ if and only if $f \circ\pi_1$ is a witness function of $BP_2$.
Similarly, \sloppy
  \begin{align*}
    P_1^{-1}\sum_{i} \Bigl( E(i,f(\pi_1(i))) \odot ( B P_{2})\Bigr)
    &= P_1^{-1}\sum_{i} \Bigl(\bigl(E(i,f(\pi_1(i)))P_2^{-1}P_2 \bigr) \odot ( B P_{2})\Bigr)\\ &= P_1^{-1}\sum_{i} \Bigl(\bigl(E(i,\pi_2^{-1}(f(\pi_1(i))))P_2 \bigr) \odot ( B P_{2})\Bigr) \\ &\phantom{{}={}} \hspace{5cm}  \text{ (by Lemma~\ref{lem_Eij_pinvariant})}\\
    &= P_1^{-1}\sum_{i} \Bigl(E(i,\pi_2^{-1}(f(\pi_1(i))))  \odot  B \Bigr)P_2 \\ &\phantom{{}={}} \hspace{5cm} \text{ (by Lemma~\ref{lem_hadamardperm})}
\end{align*}
\sloppy
Again by Lemma~\ref{lem_permutations}, $f \circ\pi_1$ is a witness function of $BP_2$ if and only if $\pi_2^{-1}\circ f \circ \pi_1$ is a witness function of $B$. Hence every witness function $g$ of $B$ is of the form $\pi_2^{-1}\circ f \circ \pi_1$, take for example $f:=\pi_2 \circ g \circ \pi_1^{-1}$ is a witness function of $P_1^{-1}BP_2$ then $g:=\pi_2^{-1}\circ f \circ \pi_1$ is a witness function of $B$, therefore
\begin{align*}
    \sem{e}(\I') &= \bigcup_{B \in \sem{e'}(\I)}
        \biggl\{
            P_1^{-1}\sum_{i} \Bigl( E(i,\pi_2^{-1}(f(\pi_1(i)))) \odot  B \Bigr)P_2
            \,\mid\,
             \\ &\phantom{{}={}} \hspace{5.5cm} \pi_2^{-1}\circ f \circ \pi_1\text{ is a witness function of } B
        \biggr\}
    \\
    &= \bigcup_{B \in \sem{e'}(\I)} \Bigl\{
            P_1^{-1}AP_2
            \,\mid\,
            A = \sum_{i} \Bigl(E(i,\pi_2^{-1}(f(\pi_1(i))))  \odot B\Bigr),
            \\ &\phantom{{}={}} \hspace{5.5cm} \pi_2^{-1}\circ f \circ \pi_1 \text{ is a witness function of } B
        \Bigr\} \\
        &=  \bigcup_{B \in \sem{e'}(\I)}\Bigl\{
            P_1^{-1}AP_2
            \,\mid\,
            A \in \mathsf{W}(B)\Bigr\}  \\
            &= \biggl\{
            P_1^{-1}AP_2
            \,\mid\,
            A \in \bigcup_{B \in \sem{e'}(\I)}\mathsf{W}(B)
        \biggl\}\\
    &= \Bigl\{
            P_1^{-1}AP_2
            \,\mid\,
            A \in \sem{\mathsf{W}(e')}(\I)
        \Bigr\}\\
        &= \Bigl\{
            P_1^{-1}AP_2
            \,\mid\,
            A \in \sem{e}(\I)
        \Bigr\}
\end{align*}
Therefore this case holds.

\noindent\textbf{Case 8.} Assume that $e = (\mathsf{cfor}\ Y_1=f_1, \ldots, Y_n=f_n\ .\ e_1, \ldots, e_n$), where $\size(Y_i) = (s_{i_1},s_{i_2})$. In this case we need to prove that $\sem{e}(\I') = \{P_{1_1}^{-1}BP_{1_2} \mid B \in \sem{e}(\I)\}$. \\
Consider,
\begin{align*}
\sem{e}(\I') &= \sem{\mathsf{cfor}\ Y_1=f_1, \ldots, Y_n=f_n\ .\ e_1, \ldots, e_n}(\I')\\
&= S'_{Y_1,m}
\end{align*}
where for $k \in \{1,\dots,m\}$ and $i \in \{1,\dots,n\}$, \begin{align*}
    S'_{Y_i,k} &= \bigcup_{\substack{
  (A'_{Y_1,k-1}, \dots, A'_{Y_n,k-1}) \\
  \in S'_{Y_1,k-1} \times \dots \times S'_{Y_n,k-1}
}} \sem{e_i}(\I'[Y_j:=A'_{Y_j,k-1} , \ \forall j \in \{1,\dots,n\}] )
\end{align*}
since, $S_{Y_i,k} = \bigcup_{\substack{
  (A_{Y_1,k-1}, \dots, A_{Y_n,k-1}) \\
  \in S_{Y_1,k-1} \times \dots \times S_{Y_n,k-1}
}} \sem{e_i}(\I[Y_j:=A_{Y_j,k-1} , \ \forall j \in \{1,\dots,n\}])$.\\

Assume that $\J' =  \I'[Y_j:=P_{j_1}^{-1}A_{Y_j,k-1}P_{j_2} , \ \forall j \in \{1,\dots,n\}]$.

By the induction hypothesis, for $i\in\{1,\ldots,n\}$, 
$\sem{e_i}(\J') = \{P_{i_1}^{-1}BP_{i_2} \mid B \in \sem{e_i}(\J)\}$ for arbitrary $\J$, where $\J'(M) = P_{i_1}^{-1}\J(M)P_{i_2}$ for all $M \in \Mnam$ and $\sem{f_i}(\I') = \{P_{i_1}^{-1}CP_{i_2} \mid C \in \sem{f_i}(\I)\}$.

We prove $S'_{Y_i,k} = \{P_{i_1}^{-1}BP_{i_2} \mid B \in S_{Y_i,k}\}$ by induction on $k$. The base case holds since,
\begin{align*}
    S'_{Y_i,0} &= \sem{f_i}(\I')\\
    &= \{P_{i_1}^{-1}CP_{i_2} \mid C \in \sem{f_i}(\I)\} \text{ (By induction hypothesis)}\\
    &= \{P_{i_1}^{-1}CP_{i_2} \mid C \in S_{Y_i,0}\}.
\end{align*}
Assume that the result holds for $k-1$, that is, $S'_{Y_i,k-1} = \{P_{i_1}^{-1}BP_{i_2} \mid B \in S_{Y_i,k-1}\}$.\\
Consider,
\begin{align*}
    S'_{Y_i,k} &= \bigcup_{\substack{
  (A'_{Y_1,k-1}, \dots, A'_{Y_n,k-1}) \\
  \in S'_{Y_1,k-1} \times \dots \times S'_{Y_n,k-1}
}} \sem{e_i}(\I'[Y_j:=A'_{Y_j,k-1} , \ \forall j \in \{1,\dots,n\}] )
\end{align*}
where, each matrix $A'_{Y_i,k-1}$ is a unique matrix with the property $A'_{Y_{i},k-1}=P^{-1}_{i_1}A_{Y_i,k-1}P_{i_2}$.
\begin{align*}
S'_{Y_i,k} &=
\bigcup_{\substack{
  (P_{1_1}^{-1}A_{Y_1,k-1}P_{1_2}, \dots, P_{n_1}^{-1}A_{Y_n,k-1}P_{n_2}) \\
  \in S'_{Y_1,k-1} \times \dots \times S'_{Y_n,k-1}
}} \sem{e_i}(\I'[Y_j:=P_{j_1}^{-1}A_{Y_j,k-1}P_{j_2} , \ \forall j \in \{1,\dots,n\}] ) \\ 
&= \bigcup_{\substack{
  (A_{Y_1,k-1}, \dots, A_{Y_n,k-1}) \\
  \in S_{Y_1,k-1} \times \dots \times S_{Y_n,k-1}
}} \sem{e_i}(\I'[Y_j:=P_{j_1}^{-1}A_{Y_j,k-1}P_{j_2}, \ \forall j \in \{1,\dots,n\}])\\
&= \bigcup_{\substack{
  (A_{Y_1,k-1}, \dots, A_{Y_n,k-1}) \\
  \in S_{Y_1,k-1} \times \dots \times S_{Y_n,k-1}
}} \sem{e_i}(\J')\\
&= \bigcup_{\substack{
  (A_{Y_1,k-1}, \dots, A_{Y_n,k-1}) \\
  \in S_{Y_1,k-1} \times \dots \times S_{Y_n,k-1}
}} \{P^{-1}_{i_1}BP_{i_2} \mid B \in \sem{e_i}(\J)\} \text{ (By induction hypothesis)}
\end{align*}
We used the induction step to obtain the third equality.\\
By Lemma~\ref{lemma_pinvariant_instances} we know that, $\I'[Y:=P_3^{-1}AP_4](M) = P_1^{-1}\I[Y:=A](M)P_2$, for all $M \in \Mnam$ where $\size (M)=(s_1,s_2)$, $\size(Y)=(s_3,s_4)$, dimension of $A$ is $\sigma(s_3) \times \sigma(s_4)$.

Note that, for $M \in \Mnam$ such that $\size(M) = (s_{i_1},s_{i_2})$ and\\
$\J'(M) =  \I'[Y_j:=P_{j_1}^{-1}A_{Y_j,k-1}P_{j_2} , \ \forall j \in \{1,\dots,n\}](M)$, then
\begin{align*}
 \J(M) &= P_{i_1}\J'(M)P_{i_2}^{-1}\\
 &= P_{i_1}\I'[Y_j:=P_{j_1}^{-1}A_{Y_j,k-1}P_{j_2} , \ \forall j \in \{1,\dots,n\}](M)P_{i_2}^{-1}\\
 &= P_{i_1}P_{i_1}^{-1}\I[Y_j:=A_{Y_j,k-1} , \ \forall j \in \{1,\dots,n\}](M)P_{i_2}P_{i_2}^{-1} \text{ (By Lemma~\ref{lemma_pinvariant_instances})}\\
 &= \I[Y_j:=A_{Y_j,k-1} , \ \forall j \in \{1,\dots,n\}](M)
\end{align*}
This implies that $\J = \I[Y_j:=A_{Y_j,k-1} , \ \forall j \in \{1,\dots,n\}]$ then,
\begin{align*}
    S'_{Y_i,k} &= \bigcup_{\substack{
  (A_{Y_1,k-1}, \dots, A_{Y_n,k-1}) \\
  \in S_{Y_1,k-1} \times \dots \times S_{Y_n,k-1}
}}\{P_{i_1}^{-1}BP_{i_2} \mid B \in \sem{e_i}(\I[Y_j:=A_{Y_j,k-1} , \ \forall j \in \{1,\dots,n\}])\} \\&= \{P_{i_1}^{-1}BP_{i_2} \mid B \in \bigcup_{\substack{
  (A_{Y_1,k-1}, \dots, A_{Y_n,k-1}) \\
  \in S_{Y_1,k-1} \times \dots \times S_{Y_n,k-1}
}}\sem{e_i}(\I[Y_j:=A_{Y_j,k-1} , \ \forall j \in \{1,\dots,n\}])\}\\
&= \{P_{i_1}^{-1}BP_{i_2} \mid B \in S_{Y_i,k}\}
\end{align*}
Let $i=1,k=m$ then, $S'_{Y_1,m} = \{P_{1_1}^{-1}BP_{1_2} \mid B \in S_{Y_1,m}\}$. As a result we have,
\begin{align*}
\sem{e}(\I')&= \{P_{1_1}^{-1}BP_{1_2} \mid B \in S_{Y_1,m}\}\\
&= \{P_{1_1}^{-1}BP_{1_2} \mid B \in \sem{\mathsf{cfor}\ Y_1=f_1, \ldots, Y_n=f_n\ .\ e_1, \ldots, e_n}(\I)\}\\
&= \{P_{1_1}^{-1}BP_{1_2} \mid B \in \sem{e}(\I)\}
\end{align*}
Therefore this final case also holds.
\end{proof}

\end{document}